\documentclass[fleqn,usenatbib]{mnras}

\usepackage{newtxtext,newtxmath}
\DeclareFontShape{OML}{cmm}{b}{it}{<-> cmmib10}{}

\usepackage[T1]{fontenc}

\DeclareRobustCommand{\VAN}[3]{#2}
\let\VANthebibliography\thebibliography
\def\thebibliography{\DeclareRobustCommand{\VAN}[3]{##3}\VANthebibliography}

\usepackage{graphicx}	
\usepackage{amsmath}	
\usepackage{subcaption}
\usepackage{graphicx}
\usepackage{natbib}
\usepackage[normalem]{ulem} 
\usepackage{orcidlink}
\DeclareRobustCommand{\authororcid}[1]{\,\orcidlink{#1}}

\title[Probing magnetar central engine in short GRBs]{Probing magnetar central engines in short GRBs through fallback accretion and extended X-ray emission}

\author[]{
Ankur Ghosh$^{1\authororcid{0000-0003-2265-0381}}$, Pal Vivek Akhileshwar$^{2,3\authororcid{0009-0001-1320-5668}}$, Jagdish C. Joshi$^{2,1\authororcid{0000-0003-3383-1591}}$, Lutendo Nyadzani$^{1\authororcid{0000-0003-3423-4713}}$,
\newauthor
Soebur Razzaque$^{1,4,5\authororcid{0000-0002-0130-2460}}$ 
\\
\\
$^{1}$Centre for Astro-Particle Physics (CAPP) and Department of Physics,
University of Johannesburg, PO Box 524, Auckland Park 2006,
South Africa\\
$^{2}$Aryabhatta Research Institute of Observational Sciences, Manora Peak,
Nainital, 263001, India\\
$^3$Department of Applied Physics , Sardar Vallabhbhai National Institute of Technology, Surat, Gujarat,India, 395 007\\
$^4$Department of Physics, The George Washington University,
Washington, DC 20052, USA\\
$^5$National Institute for Theoretical and Computational Sciences
(NITheCS), Private Bag X1, Matieland, South Africa\\
}

\date{Accepted XXX. Received YYY; in original form ZZZ}

\pubyear{\the\year{}}

\begin{document}
\label{firstpage}
\pagerange{\pageref{firstpage}--\pageref{lastpage}}
\maketitle

\begin{abstract}
Short gamma-ray bursts (sGRBs) are associated with compact binary mergers, as confirmed by the joint detection of GW~170817 and GRB~170817A. However, the nature of the post-merger remnant remains uncertain, with possible outcomes ranging from prompt black-hole formation to a long-lived millisecond magnetar. Magnetar central engines can be constrained indirectly via extended X-ray emission or late-time kilonova afterglow observations in radio. In this study, a sample of 9 sGRBs between 2016 to 2025 were selected based on their extended X-ray emission in the Swift/BAT and Swift/XRT light curves, confirmed redshift and luminosity cut-off of $10^{52}$ erg/s. We adopt a fallback accretion into a magnetar propeller model to investigate morphological changes in light curves and fit the extended emission of these events. Three energy bands were evaluated for joint BAT-XRT fitting: the XRT band (0.3–10 keV), the BAT band (15–50 keV), and native energy bands. The parameters derived from these fits are consistent with predictions for magnetar properties and fallback accretion models with an exception of GRB~231117A. Fits varied by burst, with five satisfying the XRT band, one BAT band, and the remainder three bursts are best fitted with the native bands. The inferred initial disc masses from the modelling constrain the mass ratio and total mass for the binary neutron star progenitors through a parameter space, with more massive discs favouring lower total binary masses at a given mass ratio. Finally, we highlight that future late-time radio follow-ups of kilonova afterglows from these events with MeerKAT and the upcoming SKA, will be crucial for obtaining direct evidence of magnetar central engines in compact binary mergers. 
\end{abstract}




\section{Introduction}
Gamma-ray bursts (GRBs) are among the most luminous catastrophic events in the Universe. GRBs are traditionally classified into long and short subclasses based on their prompt emission $T_{90}$ duration, spectral hardness, and progenitor systems \citep{1993ApJ...413L.101K}. sGRBs typically last for $T_{\rm 90}<$ 2 s with harder spectra than long GRBs, although the 2 s boundary is not strict \citep{2013ApJ...764..179B}. The duration also depends on instruments involved, e.g., the dividing duration between sGRBs and long GRBs is 4.2~s for the \textit{Fermi} Gamma-ray Burst Monitor (GBM) \citep{2020ApJ...893...46V}. The nearly simultaneous detection of gravitational waves from GW~170817 and its electromagnetic counterpart GRB~170817A, provided compelling evidence that at least some sGRBs originate from the binary neutron star (BNS) mergers \citep{2017ApJ...848L..13A}. Nevertheless, events such as the short-duration collapsar driven GRB~200826A and the long-duration merger driven GRB~211211A challenge this conventional classification, demonstrating substantial overlap between the two populations and highlighting the limitations of classifying GRBs solely by their prompt-emission duration \citep{2013ApJ...764..179B,2022ApJ...932....1R,2022Natur.612..228T}.

Observations obtained with the Neil Gehrels Swift Observatory (hereafter \textit{Swift}) revealed the X-ray light curves of sGRBs exhibit complex temporal behaviour that cannot be explained by the standard external-shock afterglow scenario. \citet{2011ApJ...735...23N} found that $\sim$24\% of \textit{Swift}-detected sGRBs show an extended-emission component following the initial hard spike which includes the steep decay, mid-time plateau followed by rapid decline and the late-time flaring activity, indicating the longevity of the central engine \citep{2006ApJ...642..389N, 2013MNRAS.430.1061R}. However the initial steep decline can be attributed to the high latitude emission from the prompt emission \citep{2005Natur.436..985T, 2006ApJ...647.1213O, 2024ApJ...963L..30U}. Despite having lower peak luminosity, the duration ($10^2$ - $10^{4}$ s) of the extended emission component can make the fluence comparable to the initial prompt emission spike \citep{2009ApJ...696.1871P}. Understanding the physical origin of the extended emission is crucial because any comprehensive model for sGRBs must account for the events with and without extended emission component. 

Several models have been proposed to explain the extended emission in GRBs, including spin down of millisecond magnetar \citep{2008MNRAS.385.1455M, 2012MNRAS.419.1537B}, fallback accretion \citep{2007MNRAS.376L..48R}, two-jet composition with different opening angle \citep{2011MNRAS.417.2161B}, r-process heating from the accretion disc \citep{2010MNRAS.402.2771M}, and magnetic field reconnection \citep{2011ApJ...726...90Z}. Magnetar is one of the most promising central engine for sGRBs that can survive a BNS merger if the remnant mass is lower relative to the maximum mass permitted by the neutron-star equation of state \citep{2013ApJ...771L..26G, 2016PhRvD..93d4065G}. Magnetar has already been invoked as the central engine because its dipole spin-down energy is comparable to the observed extended emission \citep{2008MNRAS.385.1455M, 2013ApJ...762L..18G}. \citet{2014MNRAS.438..240G} developed a model with the interaction of a newly formed magnetar and surrounding accretion disc to account for the extended emission. Within this scenario, the early-time behaviour is dominated by the accretion of matter onto the magnetar. At this stage, the infalling material is not fully impeded by the magnetic field, allowing the magnetar to gain angular momentum and it starts spinning-up. At later times, as the accretion rate declines, the magnetar's magnetic field rotates faster than the disc material, and the infalling material is expelled with super-Keplerian velocity via the propeller mechanism. The combined evolution of accretion, propeller-driven ejection and magnetic-dipole spin-down can produce a broad range of light curve morphologies, providing a unified framework for interpreting both extended emission and mid-time plateau in sGRBs.

\citet{2014MNRAS.438..240G} considered the formation of a static disc during the evolution which is expelled either by accretion or propeller. The disc runs out of energy while fitting the fading afterglow and prompt emission. Allowing the ejected material to fallback on to the disc can change the evolution of the central engine significantly \citep{2008MNRAS.388.1729K, 2011ApJ...734...35C, 2023MNRAS.525.5009C}. \citet{2017MNRAS.470.4925G} incorporated an additional mass supply into the disc through the fallback of material to prolong the interval over which magnetar--disc interactions become important. The mass of the disc is no longer constant in the model that results continuous change of angular momentum of the magnetar and increase the energy budget. This framework shows important improvement in fitting the early prompt emission and late-time steep decay part of the light curve. The rotational energy from the spin down of a magnetar is finite, while the luminosity depends on the propeller and dipole efficiencies and geometry of the emission. \citet{2018MNRAS.478.4323G, 2024ApJ...962....6Y} found that extreme efficiencies are required to reproduce the flaring emission in long GRB light curves.

The disk mass inferred from modelling the light curve can indirectly shed light on the BNS mass ratio and the final mass of the post-merger neutron star for an unequal binary system. Numerical-relativity calculations indicate that the amount of material remaining outside the central remnant depends on the total binary mass, mass ratio, neutron-star equation of state and nature of the merger remnant. For an unequal-mass BNS system, the inferred disc mass may therefore provide model-dependent constraints on the binary mass ratio and the mass retained by the post-merger neutron star \citep{2010CQGra..27k4105R, 2013ApJ...771L..26G}. Furthermore, it allows us to place constraints on the maximum mass of a non-rotating neutron star. This approach establishes a connection between the luminosity evolution of sGRBs, the disc mass inferred from the model, and the physical properties of the BNS. The disc property of a binary that collapses to a black hole is completely different from stable magnetar remnant \citep{2019EPJA...55..124P, 2014MNRAS.441.3444M, 2018ApJ...860...64F}. The disc masses derived from the observed light curves can therefore provide an indirect way of examining whether the binary properties required to produce the inferred disc are compatible with the formation of a magnetar central engine or not.

In this work, we are extending the fallback \& accretion framework of a magnetar central engine proposed by \citet{2017MNRAS.470.4925G} for sGRBs with extended emission between 2016 to 2025. This study will provide an independent check of whether the parameter distributions obtained for the earlier sGRB population still holds for the extended sample. The primary attention is given to the inferred disc masses constrained from the modelling, which in turn provide the properties of the BNS systems.

The paper is organized as follows. In Section 2, we describe the fallback-accretion magnetar-propeller model adopted from 
\citet{2017MNRAS.470.4925G}. Section 3, presents the sGRB sample and the treatment of the high-energy data. The fitting procedure and inferred magnetar and disc parameters are presented in Section 4. In Section 5, we use the derived disc masses to investigate the binary mass ratio, total binary mass and their dependence on the maximum neutron-star mass. The physical implications of the results are discussed in Section 6, and our main conclusions are summarized in Section 7.

\section{Sample selection}
\label{sample}

The preliminary sample comprised of 144 sGRBs to assess whether the magnetar fallback--propeller framework developed by \citet{2017MNRAS.470.4925G} remains applicable to the more recent sGRB population observed by \textit{Swift}. GRB~160410A was first discarded from our sample as it had been already analysed by \citet{2017MNRAS.470.4925G}. Since the measured $T_{90}$ duration depends on the detector energy band and can vary sometimes due to the softer extended-emission component, the catalogue classification and prompt-emission morphology were considered in addition to the conventional ($T_{90}\lesssim$2) s boundary. 

We restricted to the sample of 62 GRBs after the joint \textit{Swift}-Burst alert telescope (BAT) and X-ray telescope (XRT) detection cut-off. The BAT (15 - 50 keV) and XRT (0.3 - 10 keV) light curves were obtained from the UK \textit{Swift} Burst analyser\footnote{\url{https://www.swift.ac.uk/burst_analyser/}}. We required measured redshift of GRBs to convert the flux density to bolometric luminosity, determined through either spectroscopic or photometric observations. Out of 62 sGRB, only 22 GRBs satisfy the criterion. Motivated by an estimated limit of rotational-energy budget of $\sim5\times10^{52},\mathrm{erg}$ for a rapidly rotating magnetar \citep{2015ApJ...805...89L,2026ApJ..1000..166T}, we adopted an conversional isotropic prompt-emission energy cut of $E_{\gamma,\mathrm{iso}}<10^{52}\mathrm{erg}$, retaining 16 events. From these, we finally selected 9 GRBs exhibiting well-sampled extended X-ray emission in their \textit{Swift}-XRT light curves following the initial BAT-detected spike. Two special GRBs GRB~200826A (sGRB with supernova emission) and GRB~211211A (long GRB with kilonova emission) were excluded because of inadequate temporal coverage or insufficient data to constrain the extended component. The properties of 9 sGRBs of our sample are presented in Table \ref{tab:grb_sample}.

\begin{table*}
\centering
\caption{Prompt-emission properties of the sGRBs included in our
final sample. The redshifts were obtained from afterglow or host-galaxy
measurements. The approximate time-averaged isotropic luminosity was
calculated as $L_{\gamma,\mathrm{iso}} =
E_{\gamma,\mathrm{iso}}(1+z)/T_{90}$. Photometric or tentative
redshifts are marked accordingly.}
\label{tab:grb_sample}
\small
\begin{tabular}{lccccc}
\hline
GRB &
$T_{90}$ (s) &
$z$ &
$E_{\gamma,\mathrm{iso}}$ (erg) &
$L_{\gamma,\mathrm{iso}}$ (erg\,s$^{-1}$) &
Reference \\
\hline
160821B &
$0.48 \pm 0.07$ &
0.162 &
$(2.1 \pm 0.2)\times10^{50}$ & 
$(5.1 \pm 0.9)\times10^{50}$ &
\citet{2019ApJ...883...48L} \\
\vspace{1mm}
180805B &
1.68 &
0.661 &
$(6.7 \pm 0.8)\times10^{50}$ &
$(6.6 \pm 0.8)\times10^{50}$ &
\citet{2022MNRAS.515.4890O, 2018GCN.23078....1H} \\
\vspace{1mm}
181123B &
$0.26 \pm  0.04$ &
1.754 &
$(2.60 \pm 0.60)\times10^{50}$ &
$(2.80 \pm 0.80)\times10^{51}$ &
\citet{2020ApJ...898L..32P,2021ApJ...911L..28D} \\
\vspace{1mm}
200219A &
$1.10 \pm 0.45$ &
$0.46^{+0.18}_{-0.21}$\textsuperscript{a} &
$(1.50 \pm 1.30)\times10^{51}$ &
$(2.00 \pm 1.70)\times10^{51}$ &
\citet{2024ApJ...974..114J, 2020GCN.27305....1G} \\
\vspace{1mm}
210323A &
$1.12 \pm 0.32$ &
0.733\textsuperscript{b} &
$(1.68 \pm 0.14)\times10^{51}$ &
$(2.60 \pm 0.80)\times10^{51}$ &
\citet{2024ApJ...974..114J,2024RAA....24h5003S} \\
\vspace{1mm}
210726A &
$0.39 \pm 0.11$ &
$0.458^{+0.170}_{-0.181}$\textsuperscript{a,c} &
$(2.1 \pm 0.5)\times10^{49}$ &
$(7.85^{+3.04}_{-3.06})\times10^{49}$ &
\citet{2024ApJ...974..114J,2021GCN.30540....1V} \\
\vspace{1mm}
211023B &
$1.30 \pm 0.26$&
0.862\textsuperscript{d} &
$(1.05\pm 0.15)\times10^{51}$ &
$(1.50 \pm 0.37)\times10^{51}$ &
\citet{2021GCN.30979....1L, 2021GCN.31107....1R} \\
\vspace{1mm}
230205A &
$2.30 \pm 0.36$ &
$0.484 \pm 0.090$\textsuperscript{e} &
$(9.6 \pm 4.1)\times10^{49}$ &
$(6.2 \pm 3.1)\times10^{49}$ &
\citet{2023GCN.33280....1S, 2023GCN.33302....1T} \\
\vspace{1mm}
231117A &
0.668 &
0.257 &
$3.8\times10^{50}$ &
$7.2\times10^{50}$ &
\citet{2025ApJ...982...42S} \\
\hline
\end{tabular}

\medskip
\begin{minipage}{0.97\textwidth}
\textit{Notes.}
\textsuperscript{a} Photometric redshift inferred from host-galaxy
spectral-energy-distribution modelling.
\textsuperscript{b} The redshift adopted for GRB~210323A is not supported
by a secure spectroscopic measurement.
\textsuperscript{c} An alternative host association at $z\simeq2.38$ has
been proposed for GRB~210726A.
\textsuperscript{d} The redshift of GRB~211023B is based on the tentative
identification of a single emission line as [O\,{\sc ii} $\lambda3727$].
\textsuperscript{e} The value for GRB~230205A is the tentative
spectroscopic redshift of one candidate host galaxy.
The quoted $E_{\gamma,\mathrm{iso}}$ values should be calculated over a
common rest-frame energy interval before they are compared directly.
\end{minipage}
\end{table*}

\section{Model description}

We model the \textit{Swift}-XRT light curves for a sample of sGRBs observed between 2016 to 2025 with extended emission listed in Table~\ref{tab:grb_sample}. We adopted the magnetar propeller model with variable disc mass due to the fallback accretion to interpret the GRB central-engine activity, including X-ray plateau and flares following the prescription of \citet{2017MNRAS.470.4925G, 2018MNRAS.478.4323G}. The interaction between the magnetar and the accretion disc is governed by the relative locations of the Alfvén radius, $r_{\rm m}$, and the co-rotation radius, $r_{\rm c}$ \citep{2011ApJ...736..108P,2014MNRAS.438..240G}. $r_m$ marks the balance between magnetic pressure and the pressure due to in-falling matter, whereas $r_c$ is the radius where disc material rotates in tandem with the magnetar. Their relative positions determine two regimes: \\
\\
1. \textbf{Accretion phase ($r_m < r_c$):} At the early phase, accretion rate is high and the $r_m$ is small. The disc is not blocked by the magnetic field which results infalling of matter on to the magnetar and spin up.\\
\\
2. \textbf{Propeller phase ($r_m > r_c$):} With time  accretion rate decreases which results expansion of $r_m$. During this phase, magnetic field associated with magnetar spins faster than the disc. The infalling materials funnel out with super-Keplerian velocities as the fastness parameter $\omega = (r_m/r_c)^{3/2} >$ 1. To prevent the ejected material crosses the speed of light, the conservative approach of $r_m = 0.9 R_{\rm lc}$ was considered following \citet{2014MNRAS.438..240G}, where $R_{\rm lc}$ is the light cylinder radius where the magnetic field lines rotates at the speed of light. 
The coupled temporal evolution of the disc mass and the angular frequency is described by following equations. 
\\
\begin{align}
\dot{M}_{\mathrm{d}}
&=
\dot{M}_{\mathrm{fb}}
-
\dot{M}_{\mathrm{prop}}
-
\dot{M}_{\mathrm{acc}},
\label{eq:disc_mass_evolution}
\\
\frac{d\omega}{dt}
&=
\frac{N_{\mathrm{acc}} + N_{\mathrm{dip}}}{I}.
\label{eq:spin_evolution}
\end{align}
Here, $\dot{M}_{\mathrm{fb}}$ denotes the rate of change of fallback mass, while
$\dot{M}_{\mathrm{prop}}$ and $\dot{M}_{\mathrm{acc}}$ indicate the rate of change of propeller mass and accretion mass, respectively. The quantities $N_{\mathrm{acc}}$ and
$N_{\mathrm{dip}}$ denote the accretion and magnetic-dipole torques acting
on the magnetar, respectively. The moment of inertia of the magnetar is approximated
as $I = 0.35MR^{2}$, where $M$ and $R$ are the mass and radius of the magnetar,
respectively.

The mass of the disc is not constant, it is replenished with time and the fallback mass varies with $t^{-5/3}$. The available fallback mass is parametrized as
$M_{\rm fb} = \delta\,M_{\rm d,i}$, where $M_{\rm d,i}$
is the initial disc mass and
$\delta \equiv M_{\rm fb}/M_{\rm d,i}$ is the dimensionless ratio of the available fallback mass to the initial disc mass. The fallback timescale follows the equation $t_{\rm fb} = \epsilon \ t_{\nu}$, where $t_{\nu}$ is the viscous timescale and $\epsilon$ is also a dimensionless quantity that defines the ratio between fallback timescale and viscous timescale. The total X-ray luminosity calculated by the model can be interpreted as the summation of the propeller and dipole luminosities.
\begin{equation}
    L_{\rm model} = \frac{1}{f_B} (L_{\rm prop} + L_{\rm dip}).
\end{equation}
The parameter \(f_{\rm B}=1-\cos\theta_{\rm j}\) accounts for the collimation of the emission, with \(\theta_{\rm j}\) denoting the jet half-opening angle. The coupled equations \ref{eq:disc_mass_evolution} and \ref{eq:spin_evolution} are integrated numerically to generate a model luminosity at each observed time. The detailed formulations of the model are illustrated in Appendix~\ref{appen}.

We fit the model directly to the absorption corrected X-ray bolometric light curves in the rest-frame.  A few parameters that are kept fixed at \(\alpha=0.1\) and \(c_{\rm s}=10^{7}\ {\rm cm\,s^{-1}}\) during the calculation of the viscous timescale. The efficiency for the conversion between propeller and dipole regime is defined by $\eta = \frac{1}{2}\left\{1+\tanh\left[n\left(\Omega-1\right)\right]\right\}$ which is connected to the fastness parameter $\Omega = (r_m/r_c)^{3/2}$ and sharpness parameter ($n$) as mentioned in equation~\ref{eq:app_mag_switch}.

\subsection{Fitting process}
\label{fitting}

We considered four configurations of the model parameter sets. In the p9 configuration, all the 9 parameters are allowed to vary: surface magnetic field \(B_{\rm p}\), spin period \(P_{0}\), initial disc mass \(M_{\rm d,i}\), disc radius \(R_{\rm d}\), fallback time-scale ratio \(\epsilon\), fallback mass ratio \(\delta\), $\eta_{\rm prop}$ and $\eta_{\rm dip}$ denote the radiative efficiencies of the propeller mechanism and magnetic dipole spin-down, respectively and inverse beaming fraction \(1/f_{\rm B}\). In contrast, $\eta_{\rm prop}$ and $\eta_{\rm dip}$ are kept constant for the p7 configuration, while rest of the 7 parameters are free. We excluded the p8 and p6 configurations examined by \citet{2017MNRAS.470.4925G}, since both these configurations assume $(1/f_{\rm B}=1)$. Given $(f_{\rm B}=1-\cos\theta_{\rm j})$, this condition corresponds to ($\theta_{\rm j}=90^{\circ}$), i.e. isotropic emission. Therefore these two conditions are not relevant to the collimated-jet geometry. We did not fix n values, rather we have chosen three cases of $n = 1$, 10, and 100 for our calculation, following \citet{2017MNRAS.470.4925G}.

We have assigned wide uniform priors on the $B_{\rm p}$ and $P_{\rm 0}$ , and log-uniform priors for rest of the parameters. Posterior parameter estimation was performed using the affine-invariant Markov chain Monte Carlo sampler \textsc{emcee} \citep{2013PASP..125..306F}. The likelihood was evaluated from the residuals between the observed and model luminosities, accounting for the corresponding observational uncertainties. Each sampling run was evolved for 10,000 burn-in steps and 100 affine invariant walkers, from which the posterior distributions and parameter constraints were obtained. The optimal parameters were found by taking the median of the posterior probability distributions and their uncertainties are given by the 95 per cent percentiles. We compared the models using the corrected Akaike information criterion (AIC; \citealt{Cavanaugh2011}) and the Bayesian information criterion (BIC; \citealt{Schwarz1978}). In both cases, the model with the lower value was preferred.

\begin{table*}
\centering
\small
\setlength{\tabcolsep}{2.5pt}
\renewcommand{\arraystretch}{2.0}

\begin{tabular}{ccccccccccccc}
\hline
\textbf{GRB} &
\textbf{Band} &
\textbf{Model} &
\textbf{$n$[F]} &
\textbf{$B_{\mathrm{P}}$} &
\textbf{$P_{\mathrm{i}}$} &
\textbf{$M_{\mathrm{D,i}}$} &
\textbf{$R_{\mathrm{D}}$} &
\textbf{$\epsilon$} &
\textbf{$\delta$} &
\textbf{$\eta_{\mathrm{dip}}$} &
\textbf{$\eta_{\mathrm{prop}}$} &
\textbf{$1/f_B$} \\

&
&
&
&
$(\times10^{15}\,\mathrm{G})$ &
$(\mathrm{ms})$ &
$(\times10^{-2}\,M_\odot)$ &
$(\mathrm{km})$ &
&
&
$(\%)$ &
$(\%)$ &
\\
\hline

160821B & Native & p9 & 100 &
$5.10^{+0.82}_{-0.80}$ &
$6.63^{+2.32}_{-1.93}$ &
$0.9^{+0.533}_{-0.295}$ &
$236.29^{+11.0}_{-10.6}$ &
$565.96^{+162.1}_{-145.5}$ &
$4.77^{+1.38}_{-1.24}$ &
$26.6^{+39.2}_{-15.4}$ &
$3.48^{+5.45}_{-1.99}$ &
$360.3^{+636.9}_{-258.4}$ \\

180805B & XRT & p7 & 1 &
$7.70^{+0.60}_{-0.73}$ &
$8.62^{+1.00}_{-1.82}$ &
$0.631^{+0.260}_{-0.106}$ &
$363.08^{+25.97}_{-24.23}$ &
$0.56^{+1.78}_{-0.39}$ &
$0.0115^{+0.0136}_{-0.0061}$ &
$5\,[\mathrm{F}]$ &
$40\,[\mathrm{F}]$ &
$190.55^{+54.92}_{-67.52}$ \\

181123B & BAT & p7 & 10 &
$8.29^{+0.90}_{-0.95}$ &
$3.55^{+0.26}_{-0.30}$ &
$9.55^{+0.22}_{-0.64}$ &
$575.4^{+55.5}_{-74.3}$ &
$70.8^{+163.6}_{-29.1}$ &
$1.23^{+1.59}_{-0.34}$ &
$5[\mathrm{F}]$ &
$40[\mathrm{F}]$ &
$562.3^{+26.5}_{-49.5}$ \\

200219A & XRT & p9 & 1 &
$9.34^{+0.49}_{-0.92}$ &
$2.70^{+0.76}_{-0.47}$ &
$6.16^{+2.54}_{-2.69}$ &
$478.63^{+11.08}_{-10.90}$ &
$0.10^{+0.004}_{-0.001}$ &
$35.48^{+10.22}_{-14.10}$ &
$3.46^{+7.00}_{-1.95}$ &
$23.44^{+16.02}_{-20.35}$ &
$36.30^{+75.89}_{-21.17}$ \\

210323A & XRT & p9 & 100 &
$4.42^{+0.75}_{-0.75}$ &
$3.36^{+1.21}_{-1.05}$ &
$2.2^{+1.443}_{-0.742}$ &
$250.68^{+11.84}_{-11.31}$ &
$747.94^{+170.70}_{-216.50}$ &
$0.076^{+0.01327}_{-0.01560}$ &
$30.6^{+38.28}_{-18.02}$ &
$3.3^{+4.74}_{-1.87}$ &
$423.62^{+803.69}_{-291.68}$ \\

210726A & XRT & p7 & 100 &
$0.84^{+0.14}_{-0.13}$ &
$4.63^{+2.32}_{-1.29}$ &
$3.6^{+1.381}_{-0.939}$ &
$373.8^{+55.04}_{-55.31}$ &
$7.98^{+13.436}_{-7.235}$ &
$0.022^{+0.02495}_{-0.00706}$ &
$5[F]$ &
$40[F]$ &
$423.09^{+122.96}_{-157.43}$ \\

211023B & Native & p9 & 100 &
$4.23^{+0.75}_{-0.75}$ &
$2.40^{+1.21}_{-1.05}$ &
$2.19^{+1.44}_{-0.74}$ &
$251.19^{+11.84}_{-11.31}$ &
$741.31^{+170.70}_{-216.50}$ &
$7.58^{+1.327}_{-1.560}\times10^{-2}$ &
$30.98^{+38.28}_{-18.02}$ &
$3.39^{+4.74}_{-1.87}$ &
$426.58^{+803.69}_{-291.68}$ \\

230205A & XRT & p7 & 1 &
$7.71^{+0.56}_{-0.83}$ &
$3.76^{+0.69}_{-0.46}$ &
$7.59^{+1.53}_{-1.96}$ &
$446.68^{+31.95}_{-20.10}$ &
$85.11^{+19.60}_{-15.93}$ &
$(2.29^{+0.95}_{-0.59})\times10^{-3}$ &
$5\,[\mathrm{F}]$ &
$40\,[\mathrm{F}]$ &
$436.52^{+113.03}_{-141.39}$ \\

231117A & Native & p9 & 100 &
$9.98^{+0.01}_{-0.02}$ &
$3.11^{+0.02}_{-0.03}$ &
$9.9^{+0.00}_{-0.00}$ &
$88.27^{+2.08}_{-2.03}$ &
$0.5^{+1.494}_{-0.339}$ &
$2.0^{+3.070}_{-1.616}\times10^{-4}$ &
$8.2^{+25.57}_{-6.32}$ &
$12^{+39.60}_{-9.79}$ &
$406.17^{+1290.86}_{-307.38}$ \\

\hline
\end{tabular}

\caption{Best-fit parameters for the 
GRBs in our sample. The model is denoted by p7 or p9, and [F] denotes fixed parameters.}
\label{tab:bestfit}

\end{table*}
\begin{table*}
\raggedright
\small
\setlength{\tabcolsep}{10pt}
\renewcommand{\arraystretch}{1.15}

\end{table*}

\section{Results and discussion}
\label{sec4:results}

\subsection{Fitting results for sGRBs}

The standard magnetar propeller model with an addition of fallback accretion was implemented to the \textit{Swift}-XRT detected low luminosity sGRBs with extended emission between 2016 to 2025. This study works as an extension of the \citet{2017MNRAS.470.4925G} sample for the completeness of the population study. We adopted broad sampling intervals to allow the model parameters to explore a wide range of physically plausible values. The surface dipole magnetic field was varied over $B_{\rm p}=(10^{-3}\text{--}10)\times10^{15}\,\mathrm{G}$, while the initial spin period was restricted to $P_{0}=(0.5\text{--}100)\times10^{-3}\,\mathrm{s}$. The initial disc mass and disc radius were allowed to vary within $M_{\rm d,0}=10^{-3}\text{--}10^{2}\,\mathrm{M}_{\odot}$ and $R_{\rm d}=(50\text{--}2000)\times10^{5}\,\mathrm{cm}$, respectively. We adopted $10^{-1}\leq\epsilon\leq10^{3}$ for the fallback time-scale ratio and $10^{-5}\leq\delta\leq50$ for the fallback mass ratio. The dipole and propeller efficiencies were each varied between $0.01$ and $1$, corresponding to $1$--$100$ per cent, while the inverse beaming fraction was restricted to $1\leq1/f_{\rm B}\leq600$. Within these parameter ranges, we employed a Markov chain Monte Carlo analysis to fit the observed X-ray light curves. The best-fit parameters of all the GRBs in our sample have been reported in Table~\ref{tab:bestfit}. For each GRB, we compared the p7 and p9 configurations for the three
fixed values of the transition sharpness parameter,
$n=1$, 10, and 100. We have chosen the best-fit configuration based on the selection criteria $\Delta$AIC and $\Delta$BIC values > 10. 
\\
\subsubsection{GRB~160821B}
\label{1608221B}
 
Fig.~\ref{fig:160821B_p7_p9_comparison} illustrates the comparison between the fit for p7 and p9 configurations. Three steepness parameters n=1, n=10, and n=100 have been considered for the fitting process. Out of three energy scenarios, Native band provides substantially better fit. The fittings with 7 model parameters do not provide satisfactory results. The inferred values of magnetic field $B=5.10^{+0.82}_{-0.80}\times10^{15} \ \mathrm{G}$ and spin period $P_{\mathrm{i}}=6.63^{+2.32}_{-1.93} \ \mathrm{ms}$ suggests a highly magnetised remnant with spin period much slower than the centrifugal break-up. The large value of $\epsilon=565.96^{+162.1}_{-145.5}$ indicates the fallback material is supplied over a long timescale that is hundred times longer than the viscous timescale. The $\delta=4.77^{+1.38}_{-1.24}$ inferred from the fit suggests the fallback mass is $\sim$5 times of the initial disc mass. From the inferred values of $\eta_{\mathrm{dip}}$ and $\eta_{\mathrm{prop}}$, it is evident that a small fraction of the propeller power is required for the observable radiation. Higher value of $1/f_{\mathrm{B}}=360.3^{+636.9}_{-258.4}$ suggests a narrow jet opening angle $\theta_{\rm j} = 2.6^{\circ} - 8.0^{\circ}$. 

\subsubsection{GRB~180805B}
\label{180805B}

The light curve fitting of GRB~180805B in different configurations are shown in 
Fig.~\ref{fig:180805B_p7_p9_comparison}. The model fitting satisfies the p9 configuration with moderate stiffness parameter n = 10 for native energy bands. The 0.3-10 keV light curve fitting yields better BIC value but the BAT data points are missing at the this energy range. GRB~180805A has high magnetic field and spin period. The fallback parameters of GRB~180805B are constrained to $\epsilon=57.54^{+8.53}_{-8.56}$ and $\delta=0.79^{+0.08}_{-0.09}$. Since $t_{\mathrm{fb}}=\epsilon t_{\nu}$, the inferred fallback time-scale is approximately 58 times the viscous time-scale, indicating a gradual replenishment of the disc rather than a rapid fallback. Furthermore, the relation $M_{\mathrm{fb}}=\delta M_{\mathrm{D,i}}$ gives a nominal fallback mass of $M_{\mathrm{fb}}\simeq4.2\times10^{-2}\mathrm{M}_{\odot}$. Although the fallback mass is slightly smaller than the initial disc mass, it provides an additional reservoir capable of maintaining the accretion flow and prolonging the central-engine activity. The propeller efficiency is very small ($\eta_{\mathrm{prop}}=5.24^{+16.63}_{-3.54}\%$) like GRB~160821B which indicates only a small fraction of the rotational energy extracted through the propeller mechanism. The inferred large beaming factor indicates a highly collimated jet with $\theta_{\mathrm{j}} = {1.53^{\circ}}^{+1.37}_{-0.72}$.

\subsubsection{GRB~181123B}
\label{181123B}

Fig.~\ref{fig:181123B_p7_p9_comparison} represents the light curve fitting of GRB~181123B in the p7 and p9 configurations for the 15-50 keV energy band. The p7 configuration with $n=10$ is preferred as a best-fit because of the lowest values of both the BIC and AIC. The fitting suggests strong magnetic field of $B_{\rm p}=(8.29^{+0.90}_{-0.95})\times10^{15}\,\mathrm{G}$ with rapid spin period of $P_i=3.55^{+0.26}_{-0.30}\,\mathrm{ms}$. We obtain $\log_{10}\epsilon=1.85^{+0.52}_{-0.23}$ and $\log_{10}\delta=0.09^{+0.36}_{-0.14}$, respectively that suggests fallback time-scale is about 70 times the initial disc viscous time-scale and a total fallback mass of about 1.2 times the initial disc mass. $1/f_{\rm B}$ value suggests a very narrow jet opening angle for GRB~181123B. 

\subsubsection{GRB~200219A}
\label{200219A}

Fig.~\ref{fig:200219A_p7_p9_comparison} suggests that p9 configuration with n=1 follows the bright early emission, the decline near $t\sim1\,\mathrm{s}$, the subsequent broad hump, and the later X-ray decay of GRB~200219A. Although top 4 panels show similar results but the p9 with n = 1 was selected because of the lowest BIC value. The propeller component dominates initially but falls rapidly, while the dipole component contributes to the later hump. The $B=9.34^{+0.49}_{-0.92}\times10^{15} \ \mathrm{G}$ and $P_{\mathrm{i}}=2.70^{+0.76}_{-0.47} \  \mathrm{ms}$ obtained from the fitting is consistent with a rapidly rotating, strongly magnetized central engine. The small $\epsilon=0.10^{+0.004}_{-0.001}$ indicates fallback on a time-scale of approximately one-tenth of the viscous time-scale. For GRB~200219A, the values of $\delta=35.48^{+10.22}_{-14.10}$, and
$M_{\rm d,i}=6.16\times10^{-2}\,M_\odot$, imply a fallback mass of $M_{\rm fb}=\delta M_{\rm d,i}\simeq2.19\,M_\odot$.
This value exceeds the fallback masses inferred from the BNS merger simulations reported by \citet{2007MNRAS.376L..48R} by a factor of
approximately 60--80, making it difficult to achieve via merger-fallback interpretation. The propeller efficiency for GRB~201219A is much greater than the dipole efficiency. The $1/f_{\mathrm B}=36.30^{+75.89}_{-21.17}$ gives $\theta_{\mathrm j}={13.5^{\circ}}^{+7.5}_{-5.8}$. The jet opening angle for GRB~200219A is wider than other GRBs in our sample.

\subsubsection{GRB~210323A}
\label{GRB210323A}

Fig.~\ref{fig:210323A_p7_p9_comparison} shows GRB~210323A satisfies the 0.3-10 keV energy bands for p9 configurations. n = 1, 10, and 100 show satisfactory fit but n = 100 was chosen as the best fit based on the BIC values. GRB~210323A supports a rapidly rotating and strongly magnetised central engine. The large time-scale ratio $\epsilon=747.94^{+170.70}_{-216.50}$, implies that the fallback time-scale is several hundred times longer than the viscous time-scale. In contrast, inferred small mass ratio $\delta=0.076^{+0.013}{-0.016}$, corresponds to the small fallback mass. This strongly favour a smaller amount of material returning to the disc over a prolonged interval, providing sustained but low-rate mass supply at late times. The fixed value (n=100) represents a sharp transition between the accretion and propeller regimes. Like other two aforementioned GRBs, the dipole efficiency is much higher than the propeller efficiency. High value of inverse beaming factor constrained from the modelling suggests a narrow jet with half opening angle $\theta_{\mathrm{j}}= {3.94^{\circ}}^{+3.12}_{-1.62}$.

\subsubsection{GRB~210726A}
\label{GRB210726A}

The XRT light curve of GRB~210726A exhibits a peak at
$t\sim10^{2}$~s, followed by a shallow to sharp decline. Both the p7 and p9 configurations reproduce the peak and the subsequent decay phases for $n=1$, 10, and 100 but p7 configuration with $n=100$ was chosen as the best fit because of the lowest AIC and BIC values. The propeller component dominates during the peak of the light curve, whereas the declining phase is governed by the dipole component. The inferred magnetic field $B_{\rm p}=(0.84^{+0.14}_{-0.13})\times10^{15}$~G suggests weakest magnetic field out of all the GRBs in our sample. The fallback parameter $\epsilon=7.98^{+13.44}_{-7.24}$  corresponds to a fallback timescale that is almost 8 times the viscous timescale. The $\delta=0.022^{+0.02495}_{-0.00706}$ from the model infers the available fallback mass is approximately 2.2 per cent of the initial disc mass. Similar to other GRBs satisfying the p7 configuration, the dipole and propeller radiative efficiencies were constant at $\eta_{\rm dip}=5 \%$ and $\eta_{\rm prop}=40 \%$, respectively. The jet half-opening angle of approximately $3.9^{\circ}$ for GRB~210726A.

\subsubsection{GRB~211023B}
\label{GRB211023B}

Fig.~\ref{fig:211023B_p7_p9_comparison} shows the same model fit for GRB~211023B. The p9 configuration at n = 100 for the Native energy bands provide the satisfactory fit. n = 1 and 10 failed to track the initial rise of the light curve at XRT band. GRB~211023B has a very high magnetic field with rapid spin period. Rest of the properties of this GRB resembles with GRB~210323A as stated in section~\ref{GRB210323A}.

\subsubsection{GRB~230205A}
\label{230205A}

For GRB 230205A (see Fig.~\ref{fig:230205A_p7_p9_comparison}), the p7 configuration at n=1 with XRT energy band reproduces the bright emission recorded during the first few seconds and its subsequent decline. The propeller component switches on at approximately the time of rise in the XRT band, whereas the dotted dipole component continues to decline in the XRT band. After the peak, the solid curve follows the peak and decaying trend upto \(10^{5}\,\mathrm{s}\), although a few data points slightly lie above the tail emission. Like other GRBs in our sample, GRB~230205A has high magnetic field strength and rapid initial spin period. The initial disc mass and \(\delta=0.00229\) inferred from the model is the lowest among all the GRBs. The fitted radiation efficiencies are kept constant similar to other GRBs. The inferred $f_{\rm B}=1-\cos\theta_{\rm j}$ corresponds to a narrow jet with half-opening angle of $\theta_{\rm j}=3.88^{+0.84}_{-0.42}\,\mathrm{deg}$.

\subsubsection{GRB~231117A}
\label{231117A}

According to Fig.~\ref{fig:231117A_p7_p9_comparison}, the p9 configuration (n=10) model is the most suitable model. The fit suggests very high $B=(9.98^{+0.01}_{-0.02})\times10^{15} \ \mathrm{G}$ with rapid $P_i=3.11^{+0.02}_{-0.03} \ \mathrm{ms}$ close to centrifugal break-up. The initial disc mass is higher than other GRBs in the sample and comparable to GRB~181123B. The propeller component drops rapidly near the end of the early bright phase and rise up again around $10^{2} \ \mathrm{s}$. The small value of $\epsilon$ places the characteristic fallback timescale close to the disc viscous timescale, while small $\delta$ indicates that the fitted fallback reservoir mass is small relative to the initial disc mass. The comparable value of both the efficiencies does not prefer any suitable channel. The beaming parameter $1/f_B=406.17^{+1290.86}_{-307.38}$, corresponds to a narrow jet half-opening angle of ${4.0^{\circ}}^{+4.1}_{-2.1}$.

\subsection{Relationship among the model parameters}
\label{relation}

\begin{figure}
    \centering
    \includegraphics[width=\columnwidth]{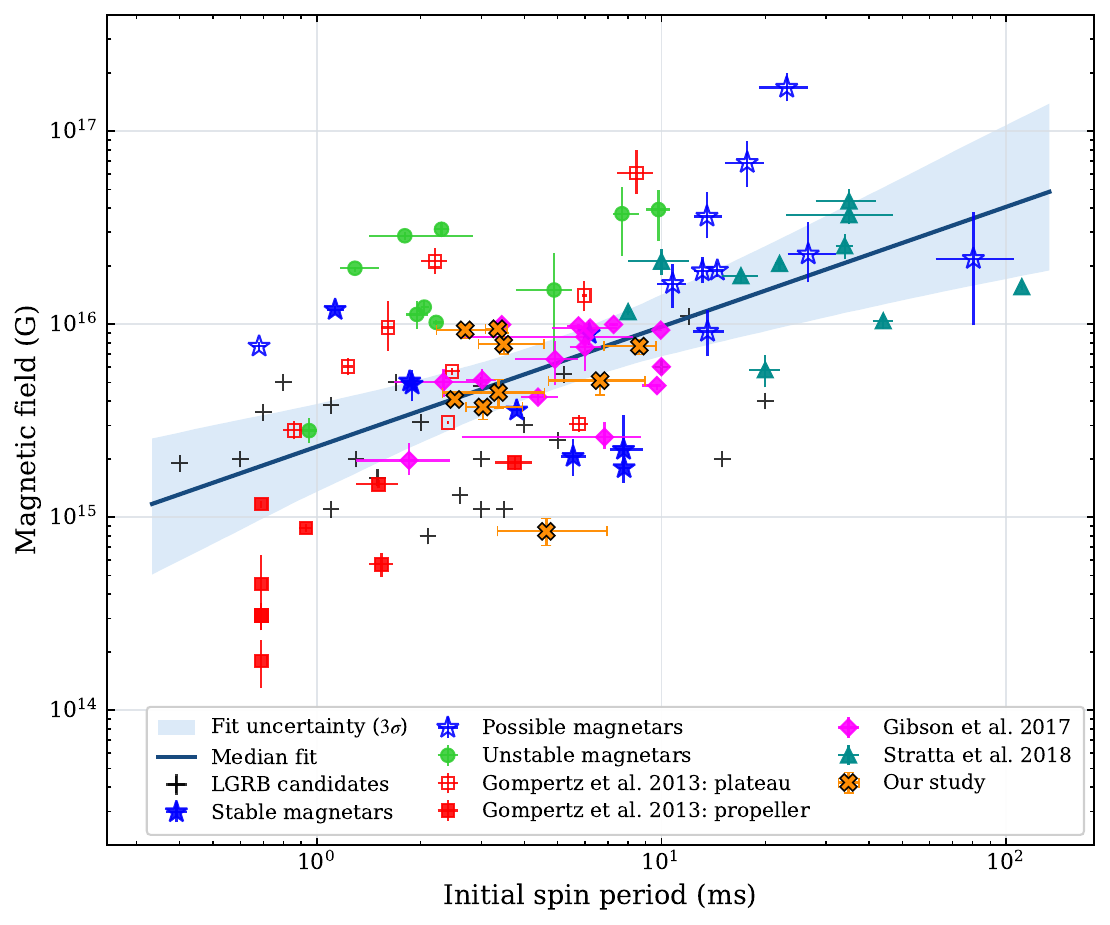}
    \caption{Correlation between the surface magnetic field $B_{\rm p}$
    and the initial spin period $P_{\rm i}$ for the complete GRB sample.
    Different symbols and colours distinguish the samples from this work
    and previous studies. The solid line shows the median bootstrap
    regression, and the shaded region marks the $3\sigma$ uncertainty
    interval. The Pearson correlation coefficient, null probability,
    regression slope, and intercept are reported in the plot.}
    \label{fig:BP_correlation}
\end{figure}

Fig.~\ref{fig:BP_correlation} depicts the relation between magnetic field (B) and initial spin period ($P_{\rm i}$) with the error bars inferred from the modelling in this work and previous studies by \citet{2014MNRAS.438..240G, 2017MNRAS.470.4925G, 2018ApJ...869..155S}. Different symbols and colours were allocated for different studies. The magnetic field and spin period values inferred from our model resemble with the previous studies. The correlation analysis was performed based on 79 GRBs. The best-fitting relation was determined using least-squares method through 30,000 Monte Carlo bootstrap realisations. $P_{\rm i}$ and B show moderately positive correlation with the relation, $B =10^{15.365 \pm 0.076}\,\mathrm{G} \left(\frac{P}{1\,\mathrm{ms}}\right)^{0.623 \pm 0.093}.$ The Pearson coefficient is r = $0.579 \pm 0.061$ and nominal probability of $p=3.13\times10^{-6}$. The solid line and shaded region represent the median straight line fit and the 3-$\sigma$ confidence region. The positive correlation supports the increasing trend of spin period with increasing magnetic field. 

\begin{figure}
    \centering
    \includegraphics[width=\columnwidth]{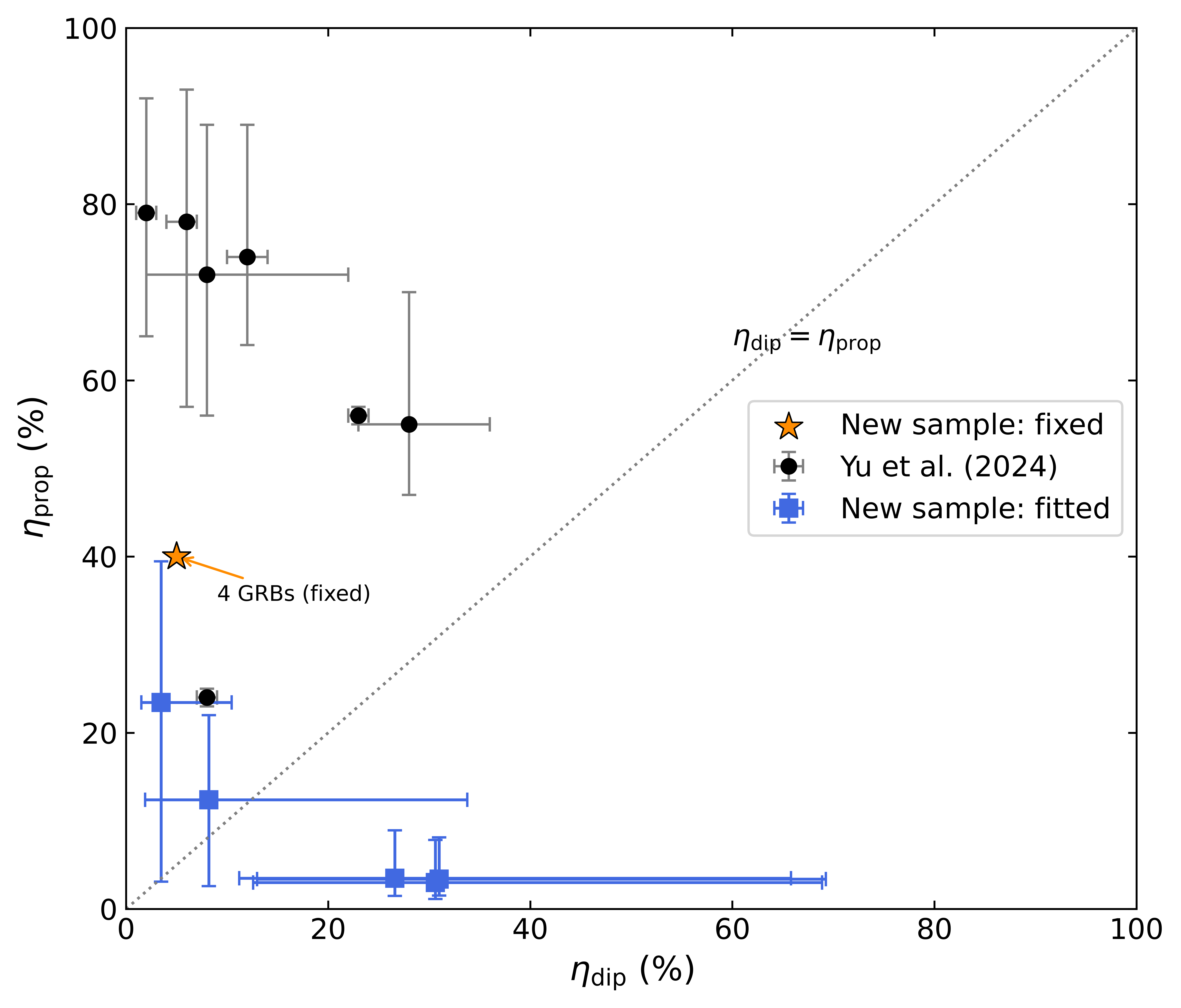}
    \caption{Correlation between the dipole efficiency $\eta_{\rm dip}$
    and the propeller efficiency $\eta_{\rm prop}$ for the complete GRB
    sample. Symbols, colours, and regression conventions follow
    Fig.~\ref{fig:BP_correlation}. The star symbol (`Fixed') indicates 4 GRBs with the constant propeller and dipole efficiencies.
    }
    \label{fig:efficiency_correlation}
\end{figure}

The comparison between the $\eta_{\rm prop}$ and $\eta_{\rm dip}$ through the magnetar propeller model is illustrated in Fig.~\ref{fig:efficiency_correlation}. The grey dotted line indicates the $\eta_{\rm prop}$ = $\eta_{\rm dip}$. Propeller is dominated for GRBs lying above the line, while GRBs lying below the line are dominated by the dipole radiation. The black circles represent long GRBs with flaring emission reported in \citet{2024ApJ...962....6Y}, showed that the propeller efficiency is a factor of two to three higher than the dipole efficiency. In contrast, three GRBs in our sample (blue squares) lie below the line indicating the dipole dominance over propeller emission. These GRBs show $\eta_{\rm dip}\sim20$--$30$\% but require only a few \% efficiency for the propeller component. GRBs~200219A and 231117A have relatively low dipole efficiencies, lie close to the equality lines. However, their uncertainties cover a substantial region of the efficiency plane. Four orange stars represent four GRBs follow the p7 configuration with fixed efficiencies at $\eta_{\rm dip}=5$\% and $\eta_{\rm prop}=40$\% following \citet{2014MNRAS.438..240G, 2017MNRAS.470.4925G}. GRBs from \citet{2024ApJ...962....6Y} require a highly efficient propeller component, whereas most of the freely fitted GRBs in our sample favour a dipole efficiency comparable to or greater than the propeller efficiency.

\subsection{Constraints on BNS parameter space}
\label{param_space}

\begin{figure*}
    \centering
    \includegraphics[width=0.8\linewidth]{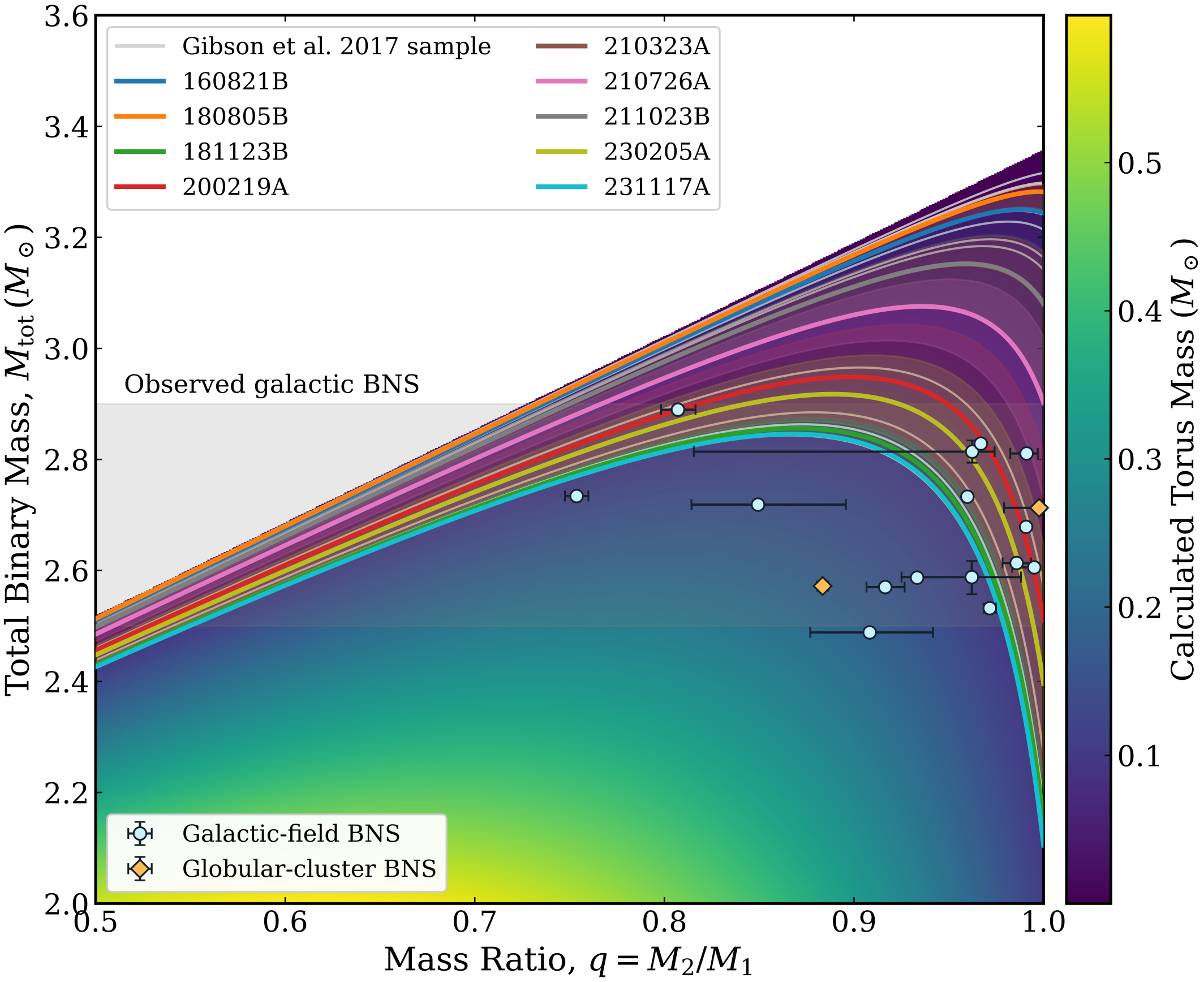}
    \caption{The mass ratio vs total binary mass parameter space derived from the initial disc masses inferred from the magnetar–fallback modelling presented in Table~\ref{tab:bestfit}. SGRB sample from \citet{2017MNRAS.470.4925G} was presented in grey scale while the coloured curves show the constraints for 9 sGRBs in our sample. Light-blue circles and orange diamonds mark Galactic-field and globular-cluster BNS systems, respectively, with asymmetric error bars on both axes. The background colour of allowed parameter space shows the variation in calculated $M_{\rm D,i}$. Observed Galactic BNSs are also highlighted in the grey scale. }
    \label{fig:param_space}
\end{figure*}

To investigate the progenitor properties of sGRB sample, we followed an indirect method to constrain the mass ratio of neutron stars in a binary system ($q$) and the total mass of the BNS remnant $M_{\rm tot}$. We adopt the formulations of torus-mass or disc mass from \citet{2010CQGra..27k4105R, 2013ApJ...762L..18G} as

\begin{equation}
M_{\rm torus} = 
[c_1(1-q)+c_2]
\left[
c_3(1+q)-\frac{M_{\rm tot}}{M_{\max}}
\right],
\label{eq:torus_mass}
\end{equation}
where $M_{\max}$ is the maximum mass of a non-rotating neutron star. We adopt $M_{\max}=1.6\,M_\odot$, with $c_1=2.974$, $c_2=0.11851$, and $c_3=1.1193$. Assuming that the initial disc mass inferred from our central-engine model represents the post-merger torus mass, $M_{\rm torus}=M_{D,i}$, equation~(\ref{eq:torus_mass}) can be rearranged as

\begin{equation}
M_{\rm tot}=M_{\max}
\left[
c_3(1+q)-
\frac{M_{D,i}}{c_1(1-q)+c_2}
\right].
\label{eq:BNS_total_mass}
\end{equation}

Fig.~\ref{fig:param_space} presents the resulting parameter space for $0.5\leq q\leq1$ and $2.0\leq M_{\rm tot}/M_\odot\leq3.6$. The background colour map represents the calculated torus mass from the modelling, while the previous GRB sample is shown as a grey envelope. The coloured curves correspond to the nine newly selected sGRBs, with their associated shaded regions representing the propagated uncertainties in $M_{D,i}$.

The torus mass decreases with increasing total binary mass at fixed $q$. Consequently, larger inferred disc masses correspond to lower $M_{\rm tot}$ solutions, whereas smaller disc masses permit comparatively higher total masses. The curvature of the individual tracks, particularly towards $q\rightarrow1$, arises from the competing mass-ratio dependence of the two terms in equation~(\ref{eq:torus_mass}). The separation between the tracks becomes more pronounced near the equal-mass limit, where the inferred total mass is increasingly sensitive to $M_{D,i}$. The mass ratio and total $M_{\rm tot}$ for the galactic-field and
globular-cluster BNS candidates were taken from Paulo Freire's compilation of pulsar mass
measurements \footnote{\url{https://www3.mpifr-bonn.mpg.de/staff/pfreire/NS_masses.html}} \citep{2016ARA&A..54..401O}. These BNS systems are mostly concentrated around high mass ratios ($q = 0.8$ to 1).

The inferred disc mass therefore constrains a correlated combination of $q$ and $M_{\rm tot}$ rather than a unique progenitor configuration. These constraints remain dependent on the adopted $M_{\max}$ and the assumed correspondence between the fitted initial disc mass and the merger torus mass. Independent gravitational-wave measurements of the binary parameters would help break this degeneracy and provide a consistency test of the magnetar--fallback scenario.

\section{Summary} 

We investigated the presence of magnetar propeller emission with fallback accretion for sample of nine \textit{Swift}-detected sGRBs with extended emission between 2016 to 2025. A comparative analysis between two configurations with fixed and freely varying radiative efficiencies have been considered. We fitted the X-ray emission of these 9 sGRBs for three energy bands (XRT, BAT, and Native bands) and three values of the sharpness parameter ($n=1$, 10, and 100) that span steep to shallow transition transitions into the propeller regime. Our study extends the model of \citet{2017MNRAS.470.4925G} to a more recent sample with extended energy bands and tests whether a common central-engine prescription can satisfy the extended temporal behaviour of sGRBs in the \textit{Swift} era.

The model fitting 9 sGRBs in our sample strongly supports a magnetised central engine with rapid spin period very close to the centrifugal breakup. The inferred fallback masses and timescales vary between different GRBs, allowing different mass replenishment history of the disc. The combination of higher fallback mass and longer fallback timescale in a few GRBs replenish the disc for a longer timescale, supporting the central-engine activity at late times \citep{2017MNRAS.470.4925G}. The model is fitting very well with the data. However, GRB~231117A shows the maximum discrepancy between the model and observations.
5 out of 9 sGRBs satisfy the freely fitted efficiencies, with median dipole efficiencies greater than their propeller efficiencies for 3 bursts. Most of the GRBs require only a few \% of the propeller power to emerge as radiation. The efficiencies are fixed in the remaining four events cannot be treated as independent measurements of this trend. The higher values of inferred 1/$f_B$ for these GRBs satisfy a jet with very narrow half opening angle. 

Combining a total of 79 GRBs, the inferred magnetic field and initial spin period satisfy a moderately positive correlation with the relation $B_{\rm p}\propto P_{\rm i}^{0.623\pm0.093}$. Most of the GRBs in our sample satisfy the correlation. GRBs from \citet{2024ApJ...962....6Y} require a highly efficient propeller component, whereas most of the freely fitted GRBs in our sample favour a dipole efficiency comparable to or greater than the propeller efficiency. A propeller dominated emission is challenging because the propeller matter is baryon rich. Such an outflow may have difficulty reaching the high Lorentz factors and radiative efficiencies normally associated with $\gamma$-ray emission \citep{2011MNRAS.413.2031M}. The lower propeller efficiency inferred from our study supports less radiatively efficient and mass-loaded propeller outflow. We have also constrained the BNS mass ratio as well as total binary mass through a parameter space and inferred disc mass from the model fitting. This mapping produces correlated parameter tracks rather than unique progenitor solutions.

The extend emission in X-ray light curves provide substantial information about the propeller magnetar emission with fallback. The late-time radio emission from the magnetar boosted ejecta and CSM interaction could provide direct evidence of the magnetar central engine and constrain the energetics of the burst and density profile of the surrounding medium \citep{2020ApJ...902...82S, 2021MNRAS.500.1708R, 2024MNRAS.527.8068G}. Independent gravitational-wave constraints would further test the proposed connection to the binary progenitors.


\section*{Acknowledgements}

AG, LN and SR where partially supported by grants from the National Research Foundation (NRF) of South Africa through NITheCS and the SA-GAMMA programme. PVA and JCJ acknowledge the computational resources provided by the Surya computing facility at ARIES, Nainital, India.

\section*{Data Availability}

The inclusion of a Data Availability Statement is a requirement for articles published in MNRAS. Data Availability Statements provide a standardised format for readers to understand the availability of data underlying the research results described in the article. The statement may refer to original data generated in the course of the study or to third-party data analysed in the article. The statement should describe and provide means of access, where possible, by linking to the data or providing the required accession numbers for the relevant databases or DOIs.



\bibliographystyle{mnras}
\bibliography{example} 




\appendix

\section{Magnetar--fallback model}
\label{appen}

We adopt the magnetar--propeller model with fallback accretion
onto magnetar followed by the equations of \citet{2017MNRAS.470.4925G}. The evolution of the mass $M_{\rm d}(t)$ of the disc and the angular frequency $\omega(t)$ of the magnetar are solved in the rest frame. We consider the stellar mass and radius to be $M=1.4\,M_\odot$ and $R=10\,\mathrm{km}$, respectively, and use $I=0.35MR^2$ for the moment of inertia. The standard convention for the magnetic moment parameter is considered as $\mu=B_{\rm p}R^3$, where $B_{\rm p}$ is the surface dipole field.

\subsection{Fallback and disc mass budget}

The characteristic timescale for gas to move throgh the disc is
$t_\nu=R_{\rm d}/(\alpha c_{\rm s})$, where $R_{\rm d}$ is constant for our calculation, $\alpha$ is a dimensionless parameter and $c_\mathrm{s}$ is the sound speed. We set $\alpha=0.1$ and $c_{\rm s}=10^7\,\mathrm{cm\,s^{-1}}$. The mass transfer rate through fallback is formulated as,
\begin{equation}
    \dot M_{\rm fb}(t) =
    \frac{M_{\rm fb}}{t_{\rm fb}}
    \left(1+\frac{t}{t_{\rm fb}}\right)^{-5/3},
    \label{eq:app_mag_fallback}
\end{equation}
where $t_{\rm fb}=\epsilon t_\nu$ and $M_{\rm fb}=\delta M_{\rm d,i}$. Here $M_{\rm d,i}$ is the initial disc mass, and $M_{\rm fb}$ is the fallback mass. The normalisation in equation~\eqref{eq:app_mag_fallback} yields the integrated mass supplied from $t=0$ to infinity is $3M_{\rm fb}/2$.

The mass flow through the inner disc is
$\dot M_{\rm vis}=M_{\rm d}/t_\nu$. The mass accretion and ejection depends on the position of the Alfv\'en radius relative to the co-rotation radius. $r_{\rm m}$ is Alfv\'en radius, $r_{\rm co}$ is the co-rotation radius, and $r_{\rm lc}$ is light-cylinder radius.
\begin{align}
    r_{\rm A}
      &= \left[\frac{\mu^4}
          {GM(3\dot M_{\rm vis})^2}\right]^{1/7},\\
    r_{\rm c}
      &= \left(\frac{GM}{\omega^2}\right)^{1/3},\\
    r_{\rm lc}
      &= \frac{c}{\omega},
\end{align}
where $G$ is the gravitational constant and $c$ is the speed
of light. The fastness parameter and the fraction of the inflow assigned to the propeller channel are
\begin{align}
    \Omega &= \left(\frac{r_{\rm m}}{r_{\rm c}}\right)^{3/2},\\
    \eta_2 &= \frac{1}{2}
             \left[1+\tanh\!\bigl(n(\Omega-1)\bigr)\right].
    \label{eq:app_mag_switch}
\end{align}
Accretion dominates when $\Omega<1$, whereas the propeller dominates when $\Omega>1$. Larger the $n$, steeper the transition. The accretion and propeller rates are formulated as,
\begin{align}
    \dot M_{\rm acc} &= (1-\eta_2)\dot M_{\rm vis},\\
    \dot M_{\rm prop} &= \eta_2\dot M_{\rm vis}.
\end{align}
These two rates sum up to $\dot M_{\rm vis}$, so the change of disc mass is,
\begin{align}
    \dot M_{\rm d}
      &= \dot M_{\rm fb}-\dot M_{\rm acc}-\dot M_{\rm prop}
       = \dot M_{\rm fb}-\dot M_{\rm vis}.
    \label{eq:app_mag_disc}
\end{align}

\subsection{Evolution of torques and spin}

The torque of the outgoing material follows the Keplerian angular momentum at $r_{\rm T}=\max(r_{\rm m},R)$. In our consideration, the
torque is set to zero when the ratio $\beta$ of stellar rotational
kinetic energy to the magnitude of the binding energy exceeds
$0.27$. We compute the ratio using
\begin{align}
    \mathcal C &= \frac{GM}{Rc^2},
    &
    |W| &= \frac{0.6Mc^2\mathcal C}{1-\mathcal C/2},\\
    \beta &= \frac{I\omega^2}{2|W|},
\end{align}
where $\mathcal C$ is the stellar compactness. The acceleration and dipole torques can be expressed as,
\begin{align}
    N_{\rm acc} &=
    \begin{cases}
       \sqrt{GMr_{\rm T}}\,
       (\dot M_{\rm acc}-\dot M_{\rm prop}), & \beta\leq0.27,\\
       0, & \beta>0.27,
    \end{cases}
    \label{eq:app_mag_material_torque}\\
    N_{\rm dip} &= -\frac{\mu^2\omega^3}{6c^3}.
    \label{eq:app_mag_dipole_torque}
\end{align}
The angular frequency evolves,
\begin{equation}
    \dot\omega = \frac{N_{\rm acc}+N_{\rm dip}}{I}.
    \label{eq:app_mag_spin}
\end{equation}
We integrate equations~\eqref{eq:app_mag_disc} and~\eqref{eq:app_mag_spin} together. The initial condition is considered as $M_{\rm d}=M_{\rm d,i}$ and $\omega=2\pi/P_{\rm i}$,
where $P_{\rm i}$ is the initial spin period. 

\subsection{Luminosity components}

The dipole luminosity is calculated from the spin-down power
$-\omega N_{\rm dip}$. For the propeller, we subtract the
power needed to unbind the ejected gas from the rate at which
the material torque extracts rotational energy. The luminosity components are
\begin{align}
    L_{\rm dip}
      &= \eta_{\rm dip}\,
         \frac{\mu^2\omega^4}{6c^3},\\
    L_{\rm prop}
      &= \eta_{\rm prop}
        \left[-N_{\rm acc}\omega
            -\frac{GM\dot M_{\rm prop}}{r_{\rm m}}\right]_+,
    \label{eq:app_mag_propeller_lum}
\end{align}
The factors $\eta_{\rm dip}$ and $\eta_{\rm prop}$ are the conversion factor from power to radiation, while $\eta_2$ in equation~\eqref{eq:app_mag_switch} controls the
mass partition. The isotropic-equivalent model luminosity
compared with the data is
\begin{equation}
    L_{\rm model} = \frac{L_{\rm dip}+L_{\rm prop}}{f_{\rm B}},
    \qquad f_{\rm B}=1-\cos\theta_{\rm j},
    \label{eq:app_mag_luminosity}
\end{equation}
with $\theta_{\rm j}$ the jet half-opening angle.

\begin{table}
\centering
\begin{tabular}{cccc}
\hline
\textbf{GRB} &
$\boldsymbol{\chi^2_{\mathrm{red}}}$ &
\textbf{AICc} &
\textbf{BIC} \\
\hline

160821B & 1.47  & 145.65 & 166.52 \\
180805B & 1.99  & 143.28 & 157.47 \\
181123B & 6.35  & 68.18  & 49.74  \\
200219A & 3.25  & 402.74 & 421.71 \\
210323A & 4.97  & 163.83 & 163.83 \\
210726A & 6.37  & 70.91  & 56.72  \\
211023B & 3.86  & 125.29 & 132.62 \\
230205A & 3.56  & 90.83  & 94.56  \\
231117A & 16.58 & 580.24 & 591.005 \\

\hline
\end{tabular}
\end{table}

\begin{figure*}
    \centering
    \includegraphics[width=\linewidth]{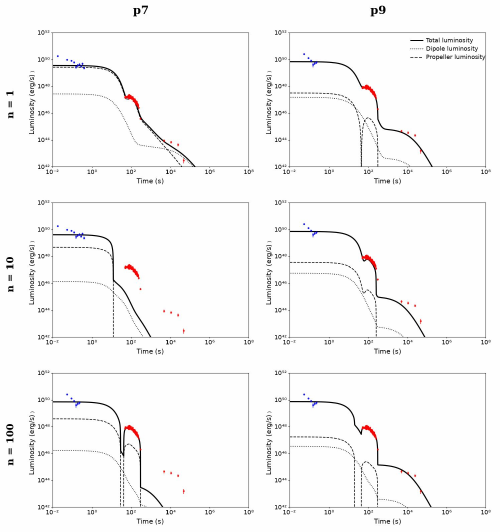}
    \caption{The light curve fitting of GRB~160821B with magnetar propeller model at 0.3 - 10 keV. The left and right columns show the fittings in the p7 and p9 configurations, respectively. The top to bottom rows correspond to $n=1$, $10$, and $100$. The solid, dotted, and dashed black curves represent the total,
    dipole, and propeller luminosities, respectively.}
    \label{fig:160821B_p7_p9_comparison}
\end{figure*}

\begin{figure*}
    \centering
    \includegraphics[width=\linewidth]{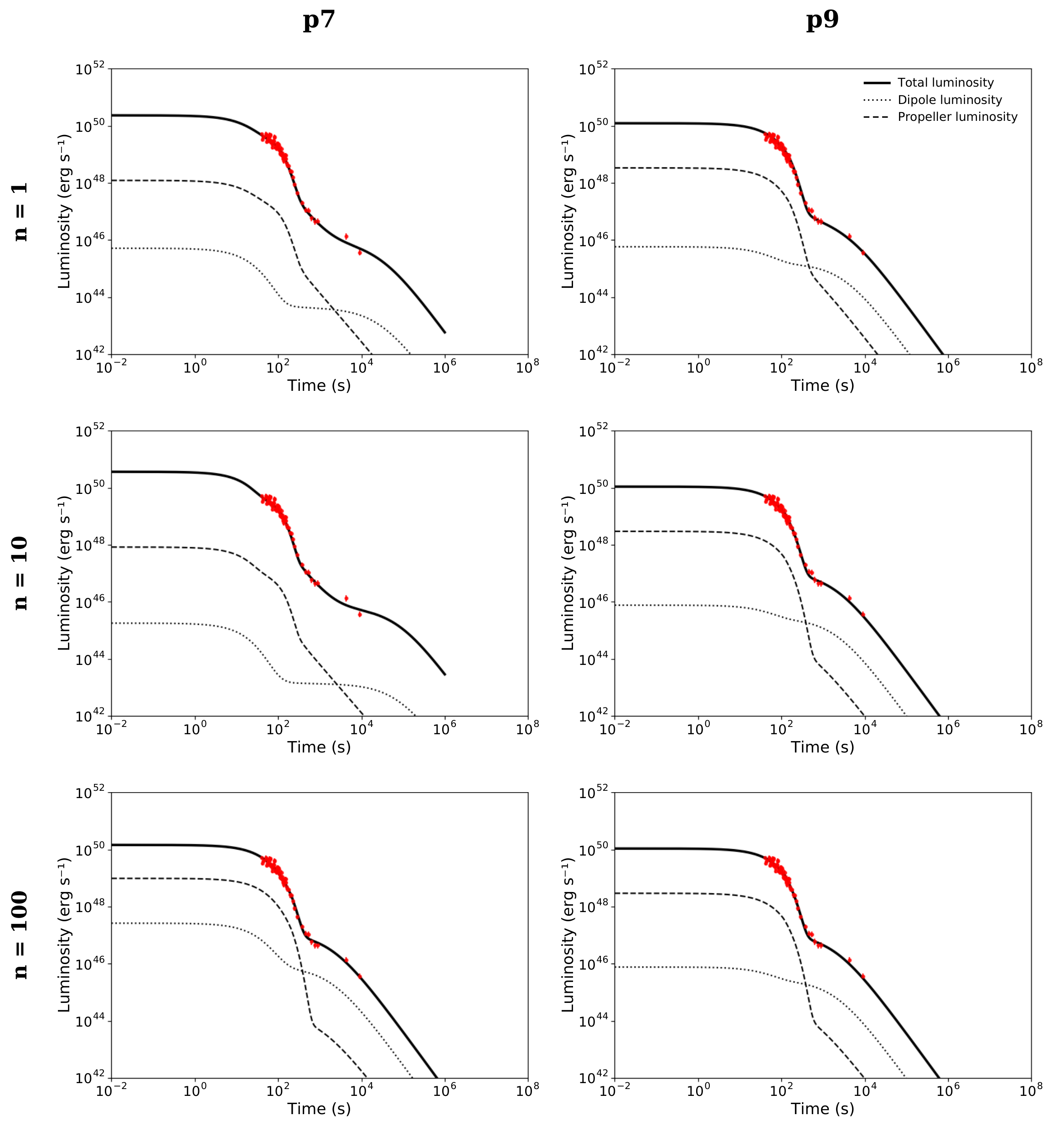}
    \caption{The light curve fitting of GRB~180805B with magnetar propeller model at 0.3 - 10 keV. Rest of the fitting parameters are same as Fig.~\ref{fig:160821B_p7_p9_comparison}.}
    \label{fig:180805B_p7_p9_comparison}
\end{figure*}

\begin{figure*}
    \centering
    \includegraphics[width=\linewidth]{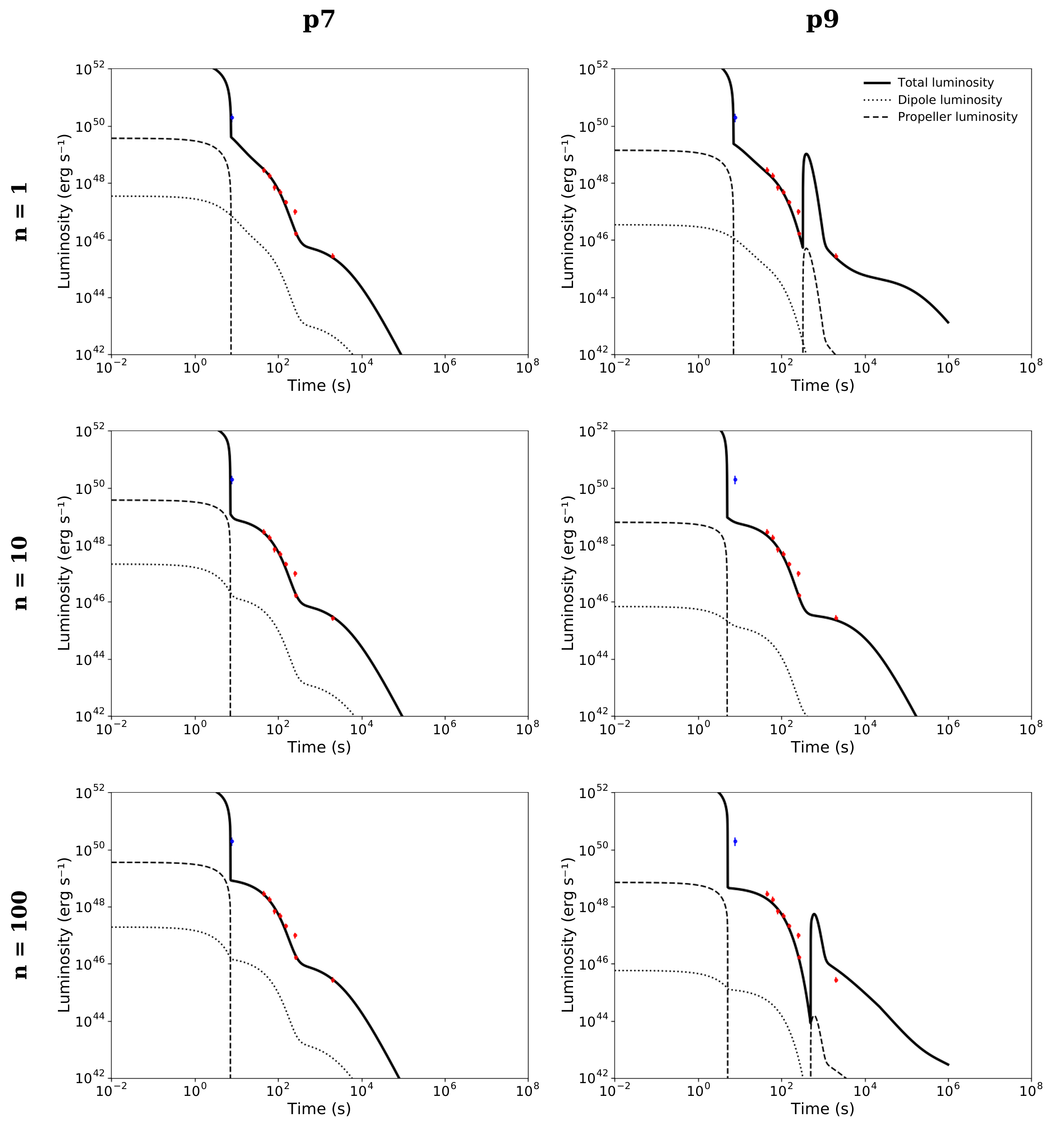}
    \caption{The light curve fitting of GRB~181123B with magnetar propeller model at 15 - 50 keV. Rest of the fitting parameters are same as Fig.~\ref{fig:160821B_p7_p9_comparison}.}
    \label{fig:181123B_p7_p9_comparison}
\end{figure*}

\begin{figure*}
    \centering
    \includegraphics[width=\linewidth]{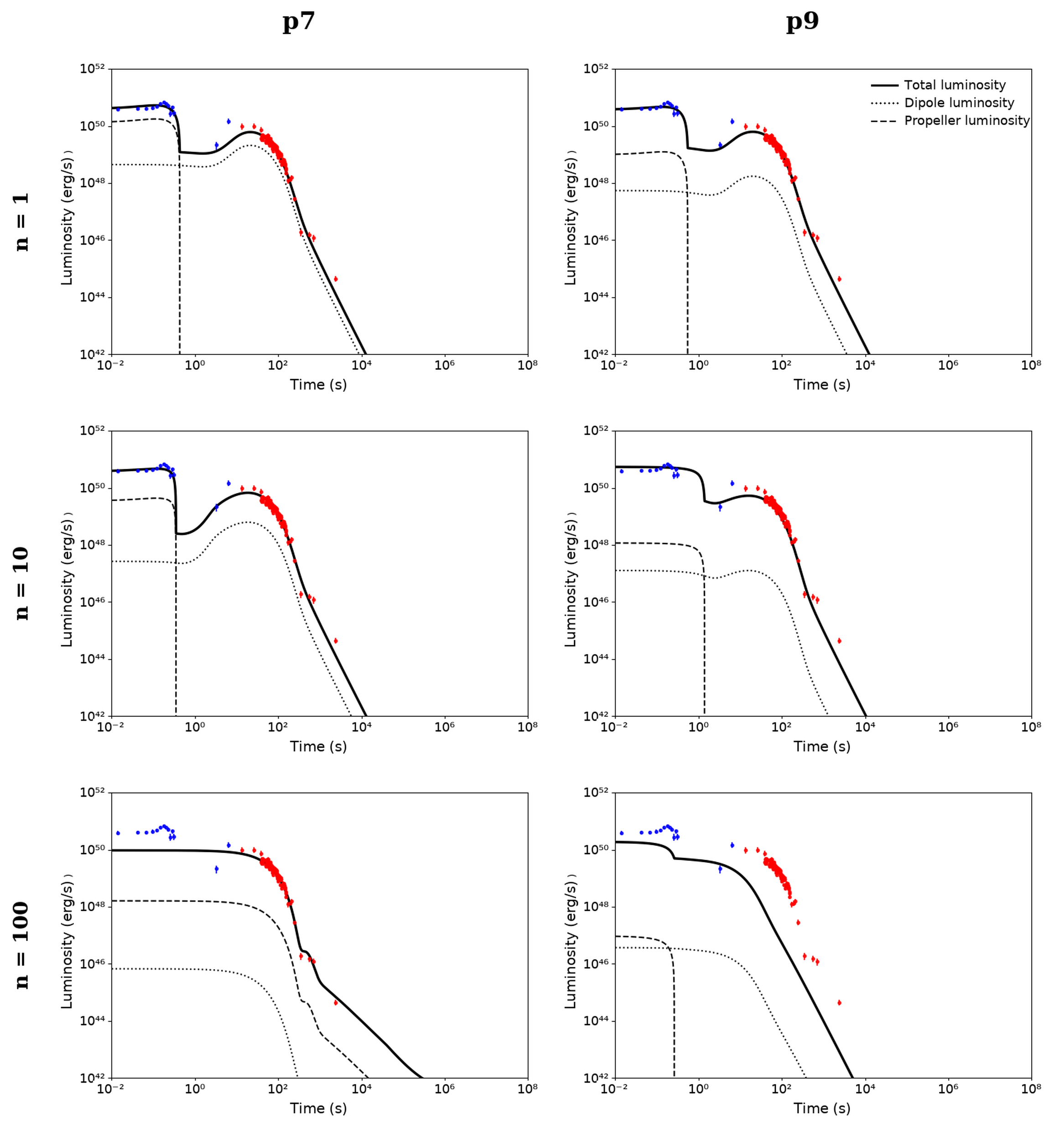}
    \caption{The light curve fitting of GRB~200219A with magnetar propeller model at 0.3 - 10 keV. Rest of the fitting parameters are same as Fig.~\ref{fig:160821B_p7_p9_comparison}.}
    \label{fig:200219A_p7_p9_comparison}
\end{figure*}

\begin{figure*}
    \centering
    \includegraphics[width=\linewidth]{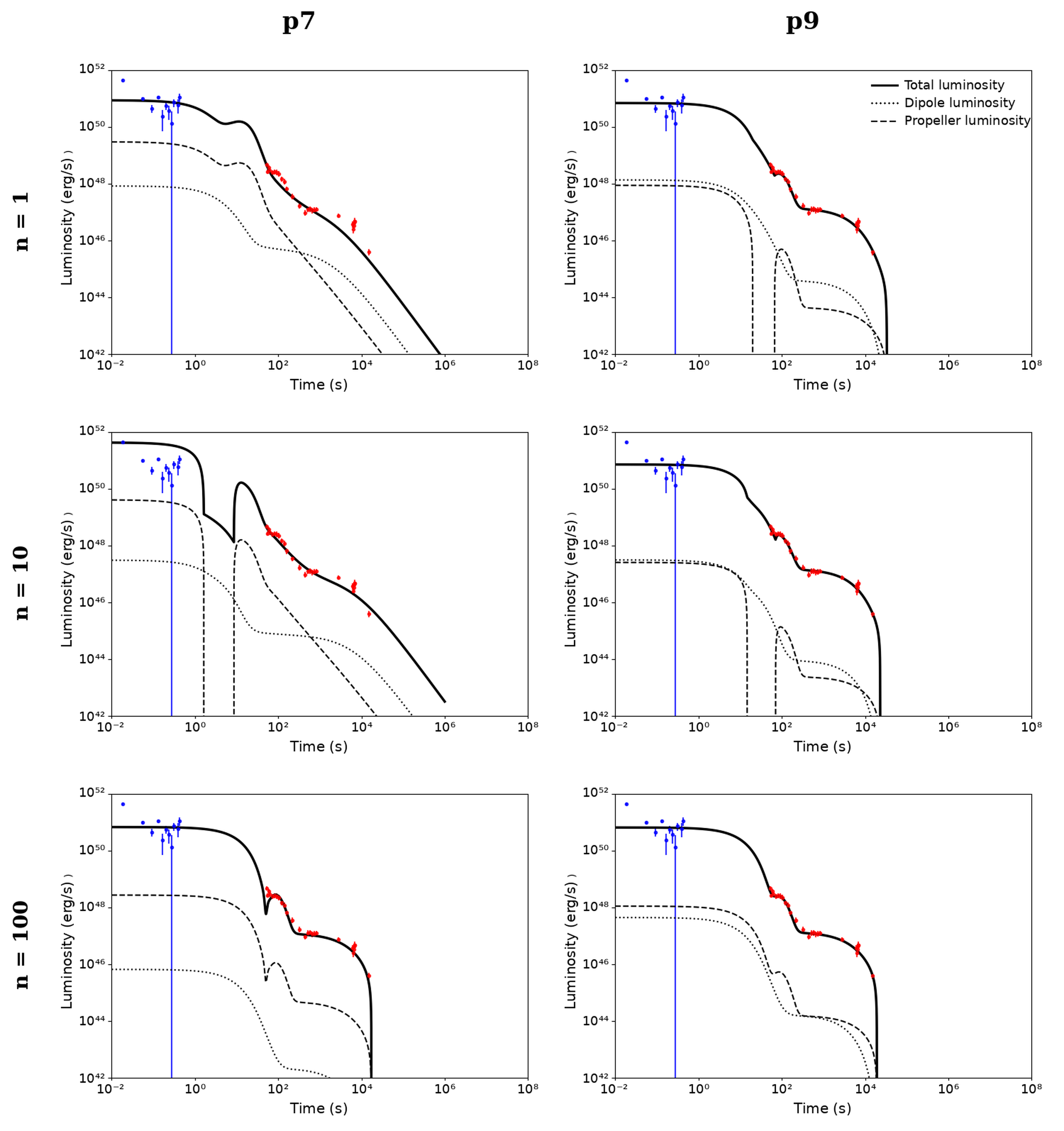}
    \caption{The light curve fitting of GRB~210323A with magnetar propeller model at 0.3 - 10 keV. Rest of the fitting parameters are same as Fig.~\ref{fig:160821B_p7_p9_comparison}.}
    \label{fig:210323A_p7_p9_comparison}
\end{figure*}

\begin{figure*}
    \centering
    \includegraphics[width=\linewidth]{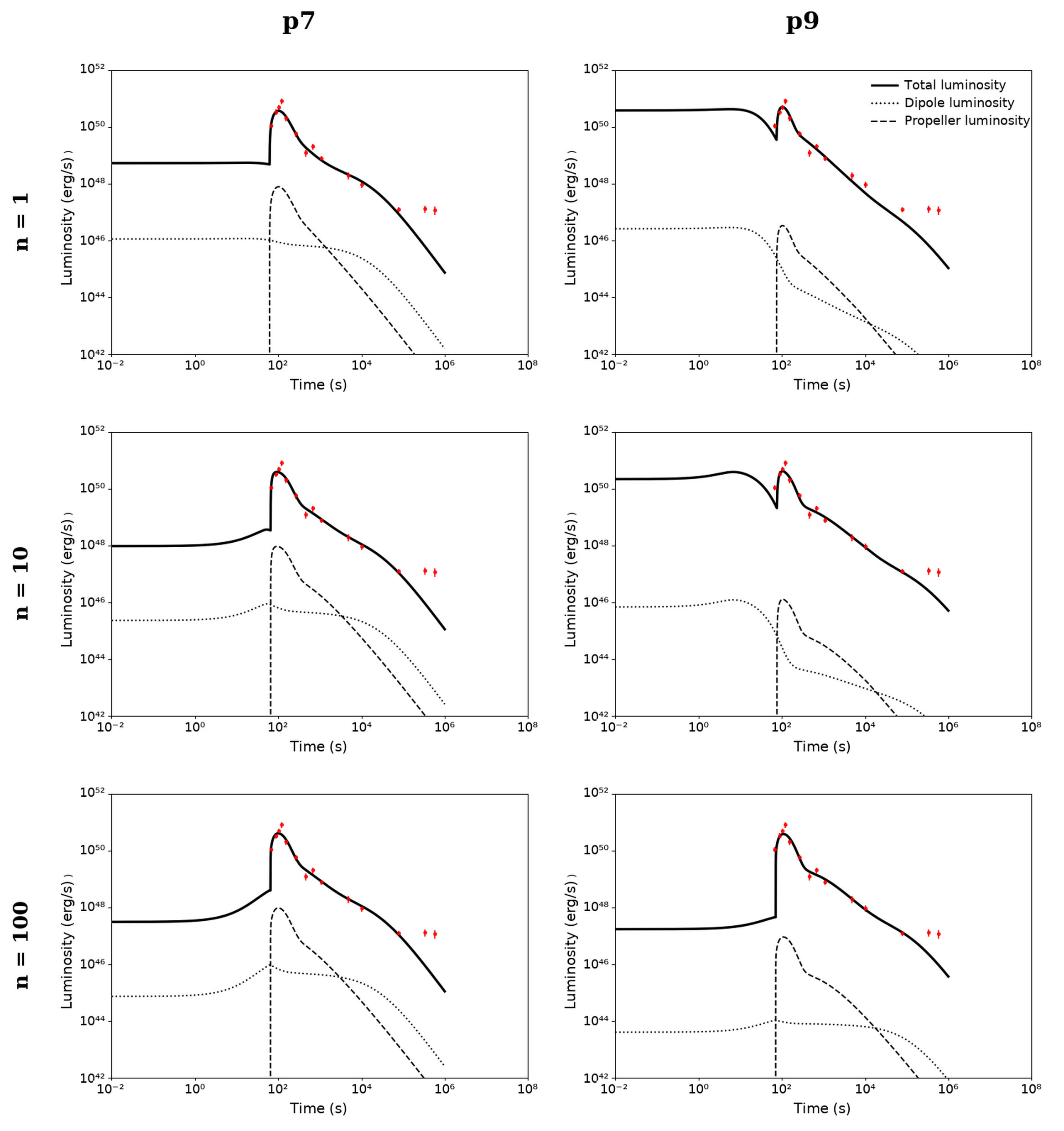}
    \caption{The light curve fitting of GRB~210726A with magnetar propeller model at 0.3 - 10 keV. Rest of the fitting parameters are same as Fig.~\ref{fig:160821B_p7_p9_comparison}.}
    \label{fig:210726A_p7_p9_comparison}
\end{figure*}

\begin{figure*}
    \centering
    \includegraphics[width=\linewidth]{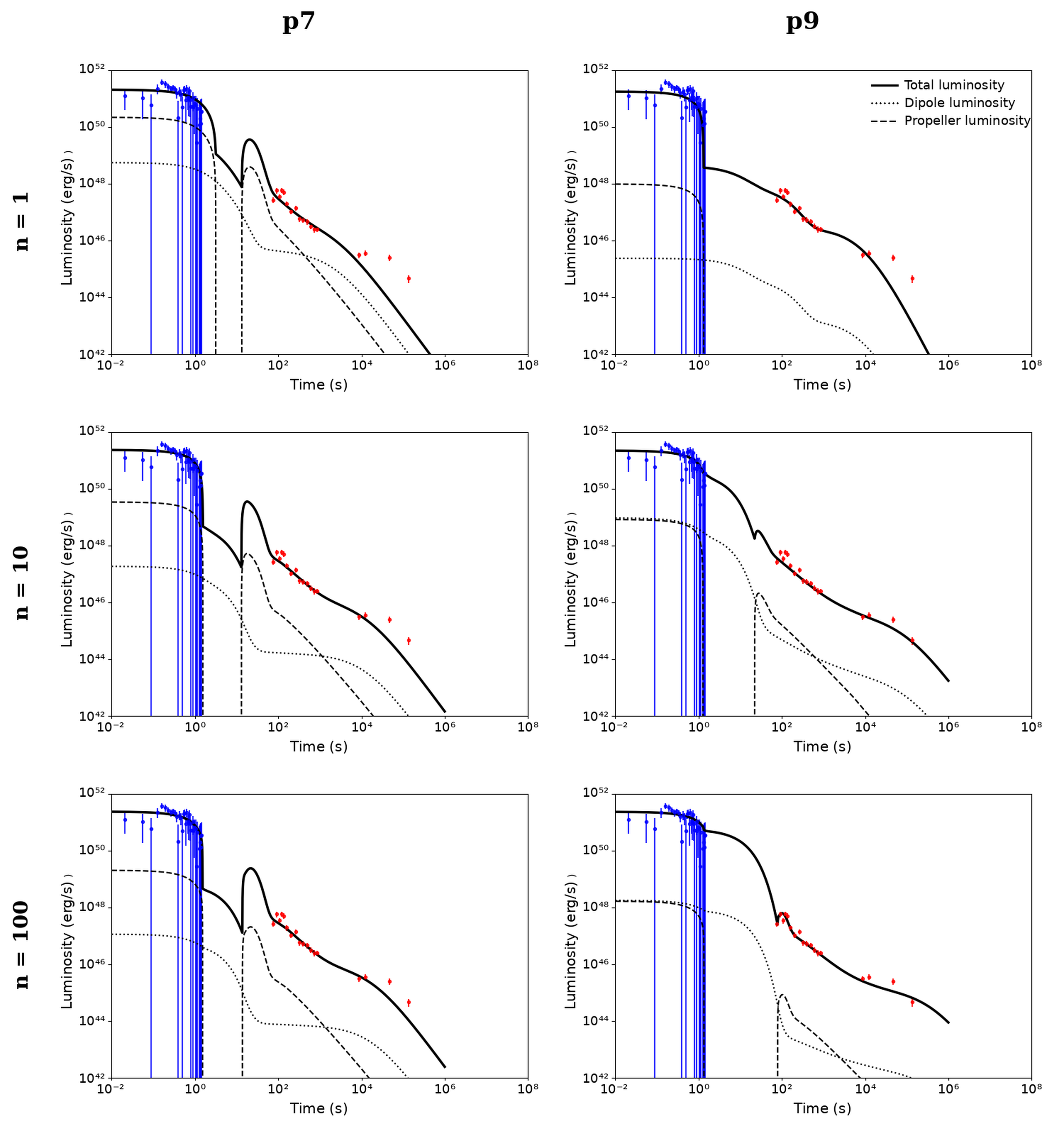}
    \caption{The light curve fitting of GRB~211023B with magnetar propeller model at Native energy band. Rest of the fitting parameters are same as Fig.~\ref{fig:160821B_p7_p9_comparison}.}
    \label{fig:211023B_p7_p9_comparison}
\end{figure*}

\begin{figure*}
    \centering
    \includegraphics[width=\linewidth]{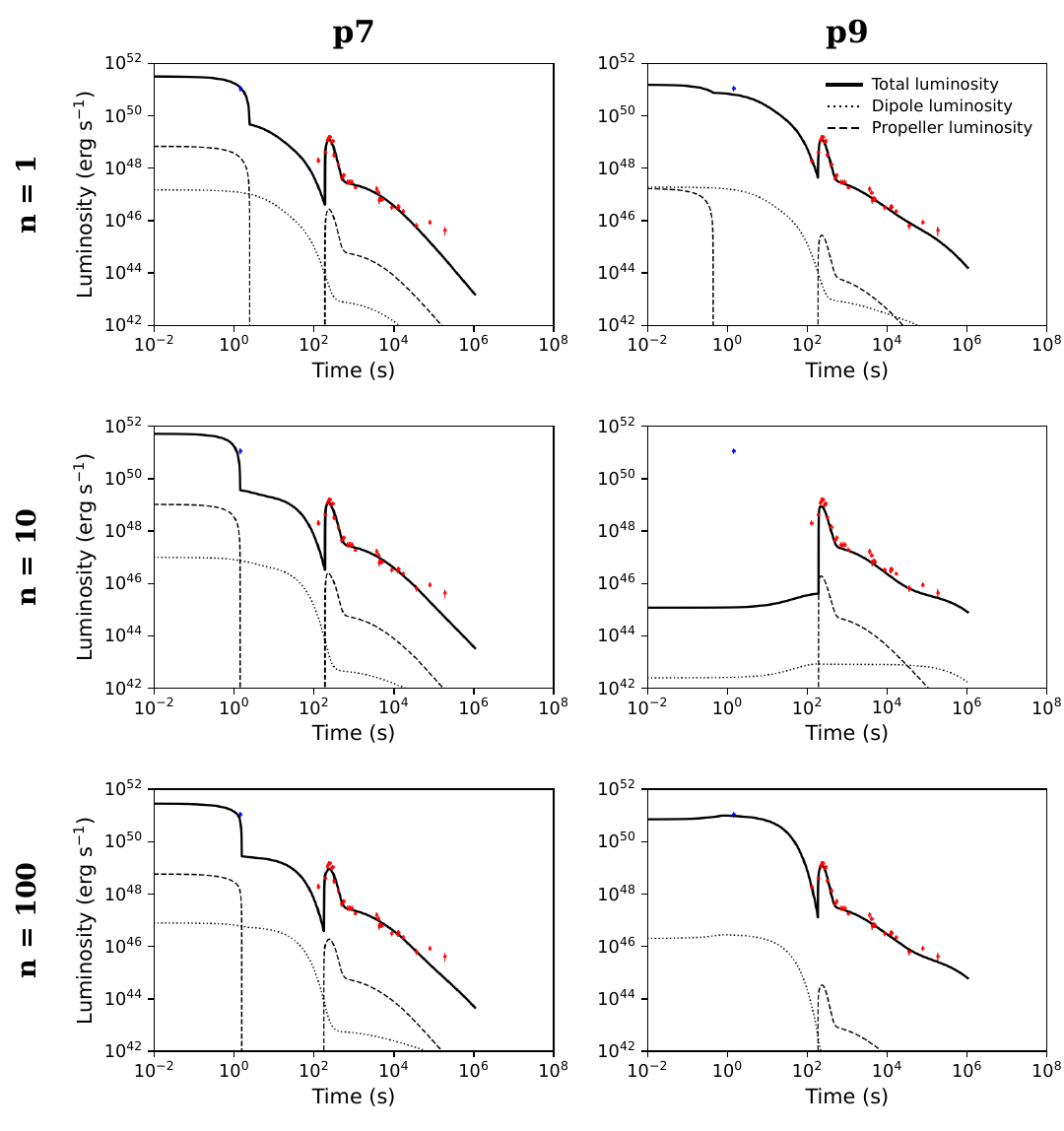}
    \caption{The light curve fitting of GRB~230205A with magnetar propeller model at 0.3 - 10 keV. Rest of the fitting parameters are same as Fig.~\ref{fig:160821B_p7_p9_comparison}.}
    \label{fig:230205A_p7_p9_comparison}
\end{figure*}

\begin{figure*}
    \centering
    \includegraphics[width=\linewidth]{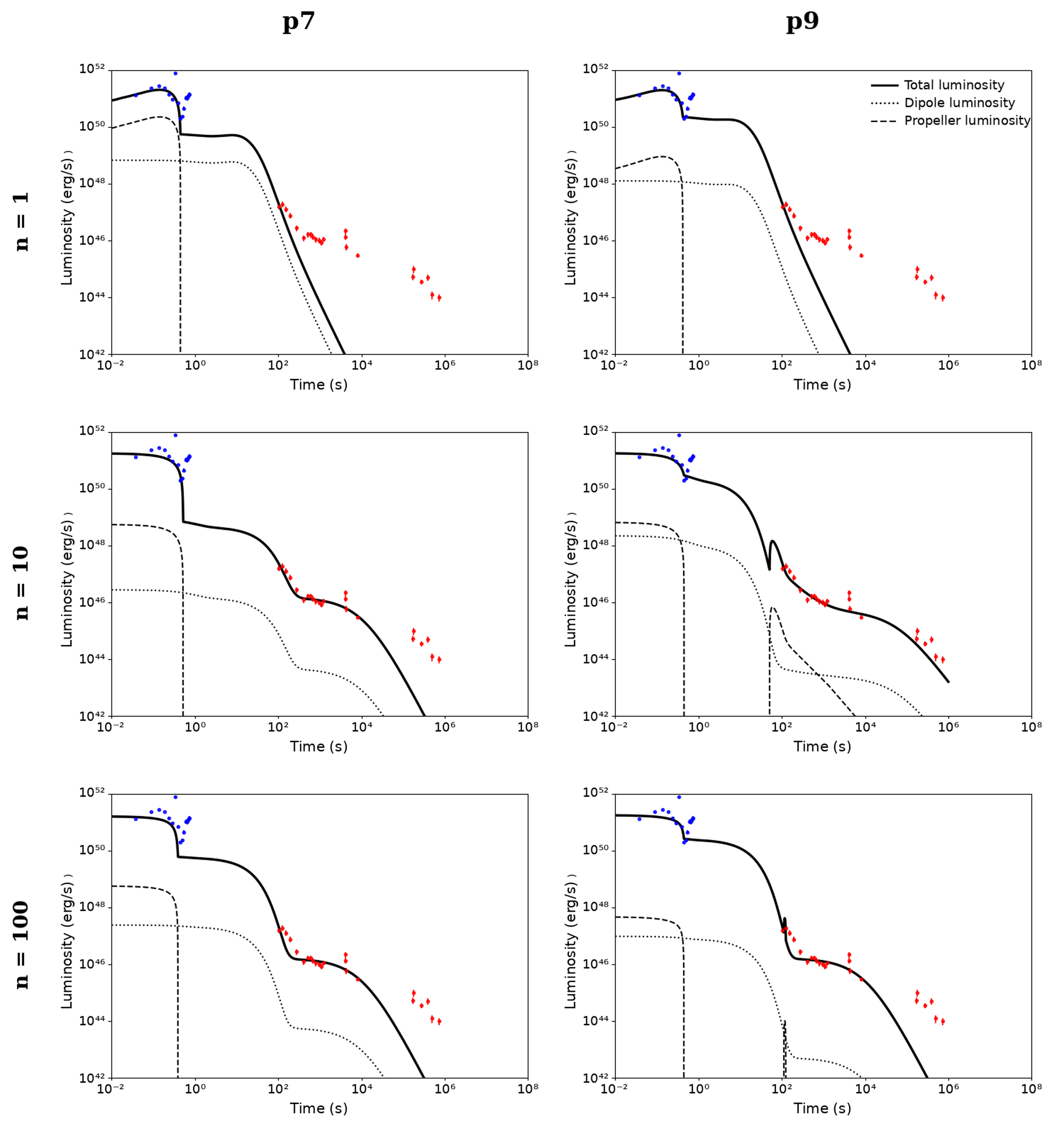}
    \caption{The light curve fitting of GRB~231117A with magnetar propeller model at Native energy bands. Rest of the fitting parameters are same as Fig.~\ref{fig:160821B_p7_p9_comparison}.}
    \label{fig:231117A_p7_p9_comparison}
\end{figure*}

\section{Posterior distributions of the model parameters}
\label{app:corner_plots}

\begin{figure*}[p]
    \centering
    \includegraphics[width=0.95\textwidth]
    {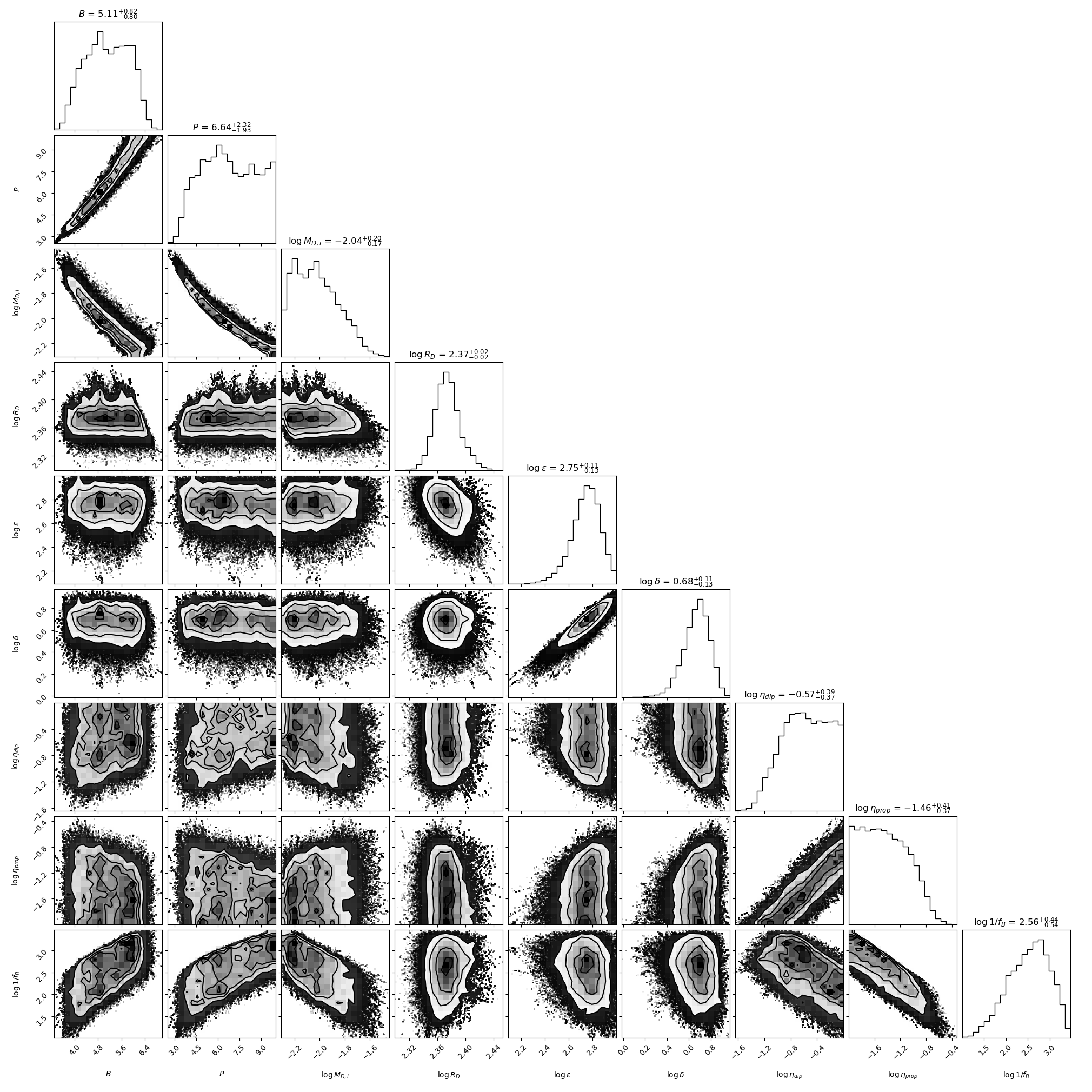}
    \caption{Corner plot showing the posterior
    distributions of the magnetar propeller model parameters
    for GRB~160821B obtained using the p9 configuration.}
    \label{fig:corner_160821B}
\end{figure*}

\begin{figure*}[p]
    \centering
    \includegraphics[width=0.95\textwidth]
    {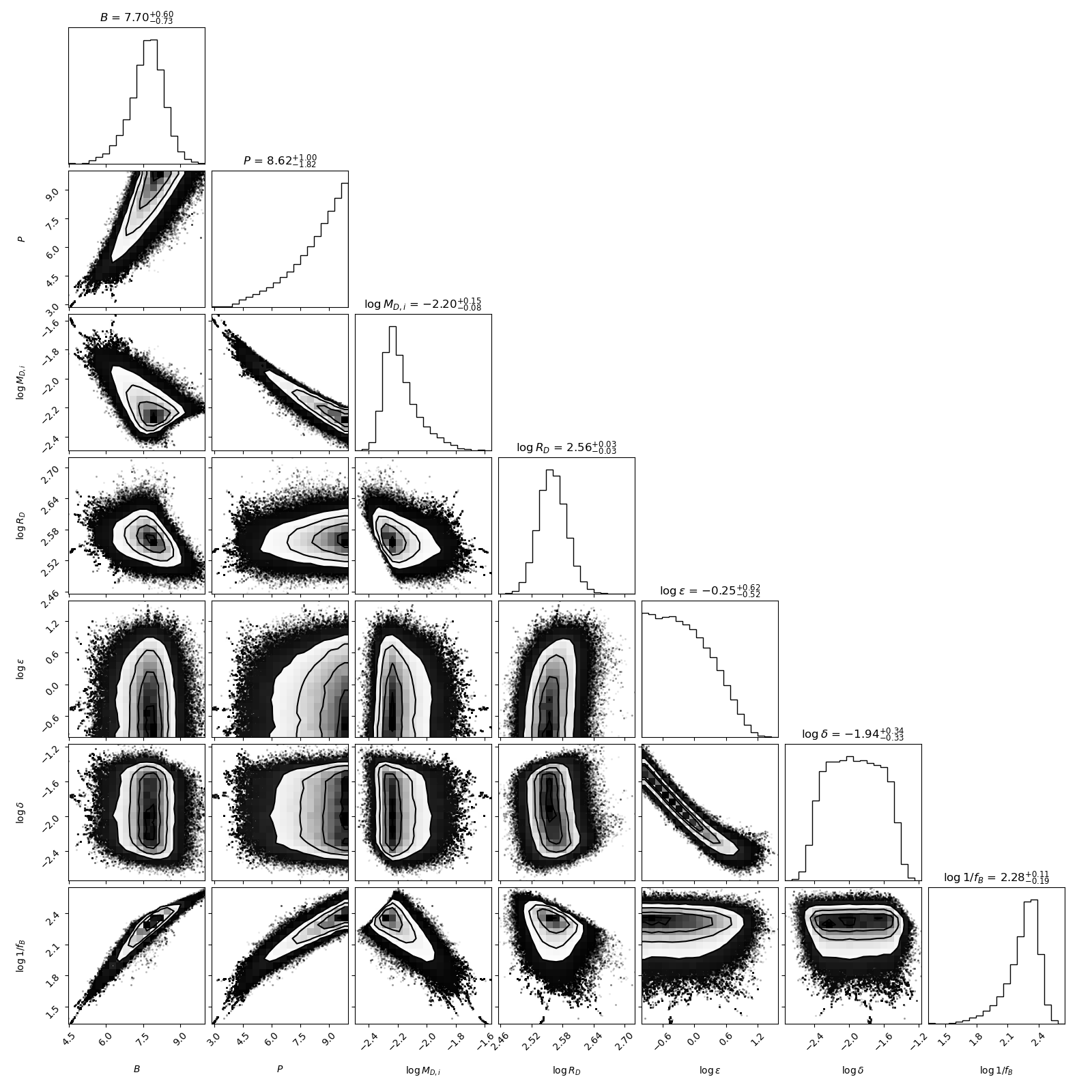}
    \caption{Corner plot showing the posterior
    distributions of the magnetar propeller model parameters
    for GRB~180805B obtained using the p7 configuration.}
    \label{fig:corner_180805B}
\end{figure*}

\begin{figure*}[p]
    \centering
    \includegraphics[width=0.95\textwidth]
    {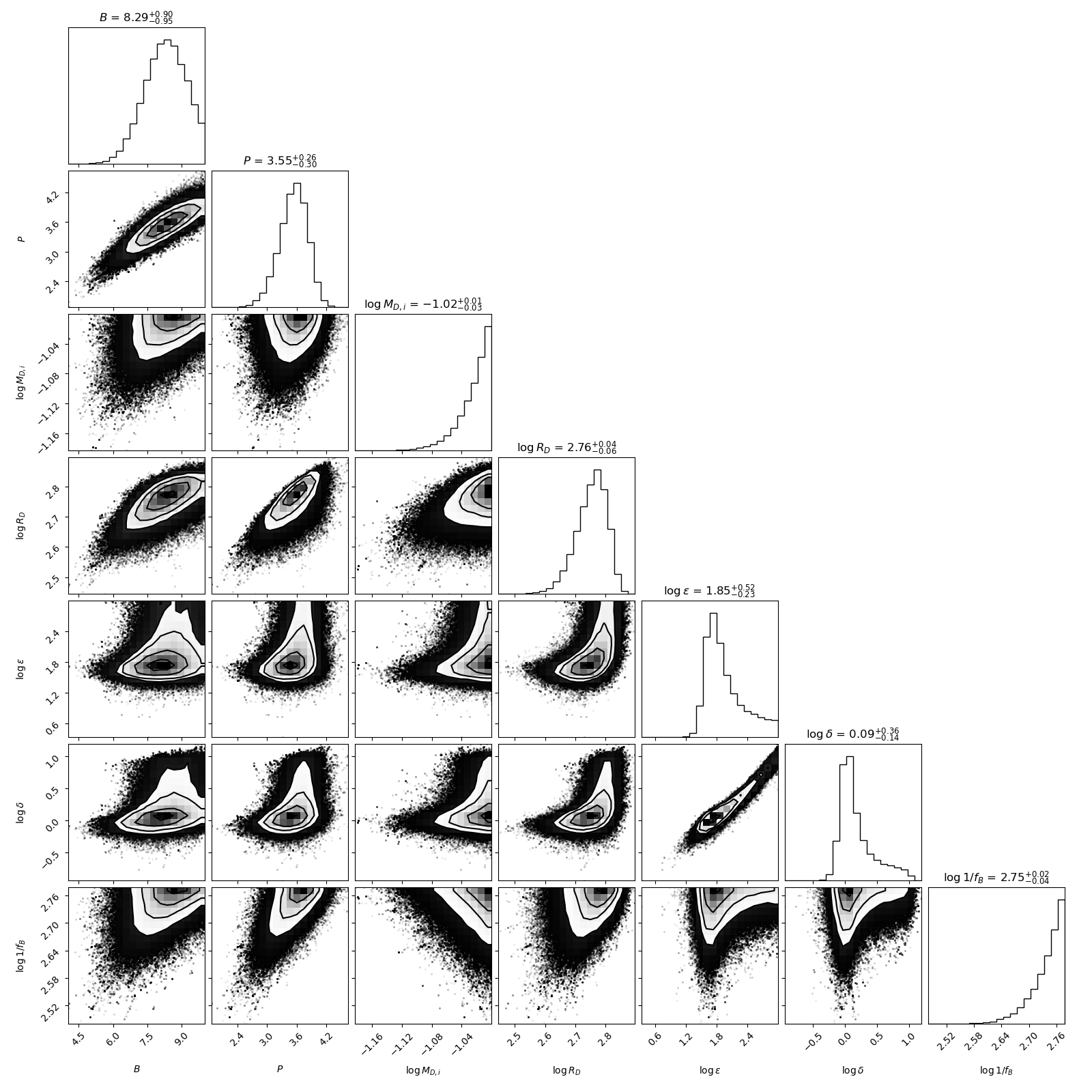}
    \caption{Corner plot showing the posterior
    distributions of the magnetar propeller model parameters
    for GRB~181123B obtained using the p7 configuration.}
    \label{fig:corner_181123B}
\end{figure*}

\begin{figure*}[p]
    \centering
    \includegraphics[width=0.95\textwidth]
    {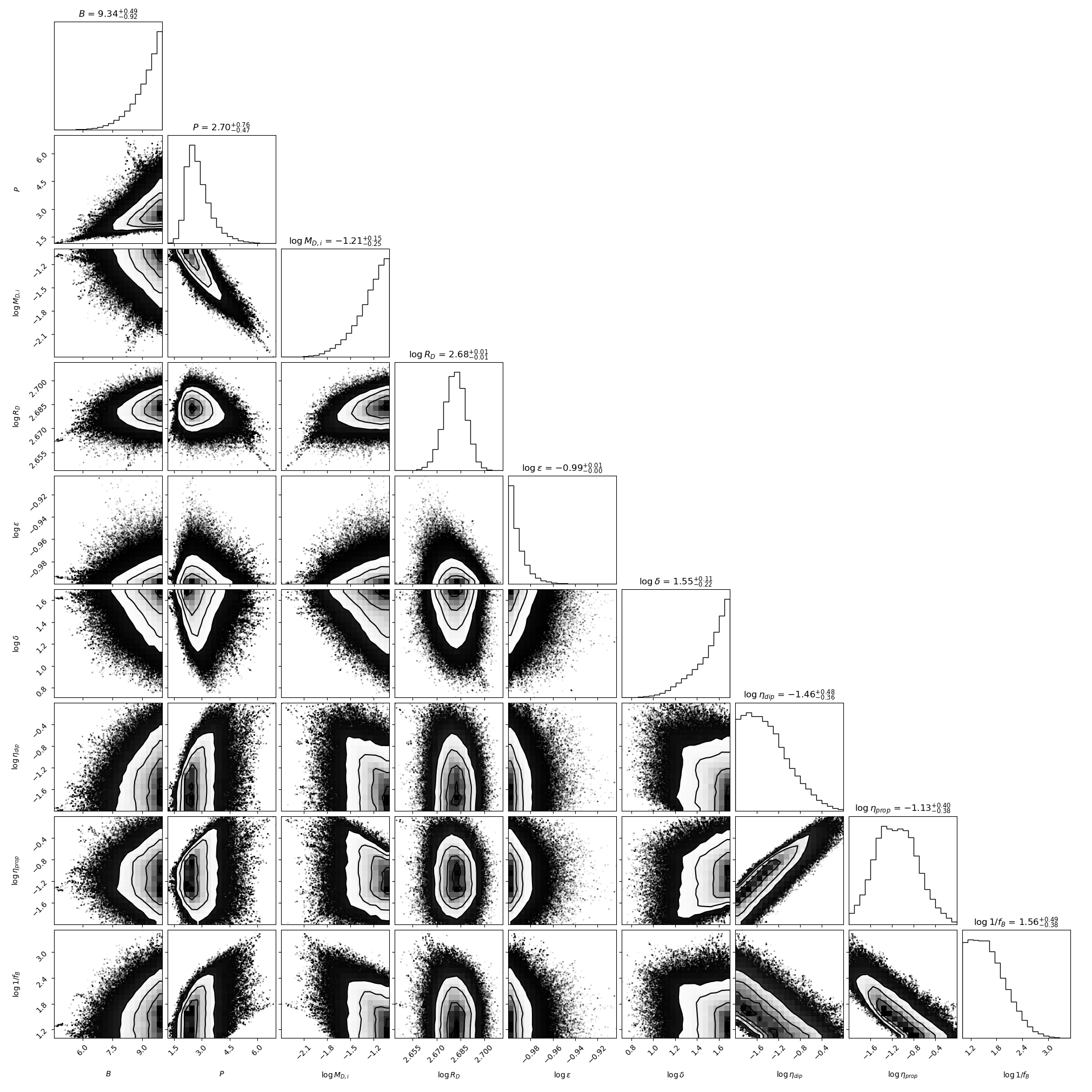}
    \caption{Corner plot showing the posterior
    distributions of the magnetar propeller model parameters
    for GRB~200219A obtained using the p9 configuration.}
    \label{fig:corner_200219A}
\end{figure*}

\begin{figure*}[p]
    \centering
    \includegraphics[width=0.95\textwidth]
    {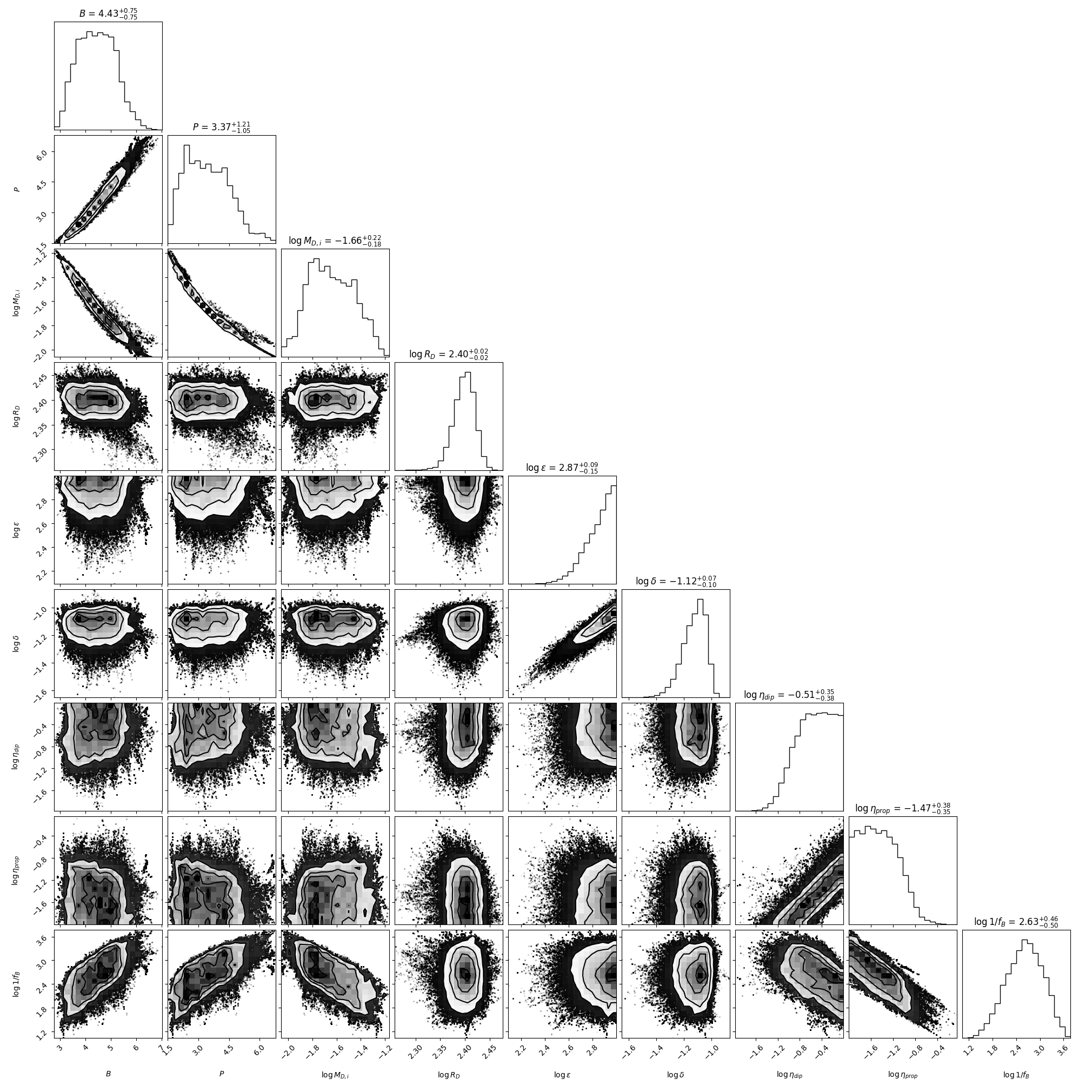}
    \caption{Corner plot showing the posterior
    distributions of the magnetar propeller model parameters
    for GRB~210323A obtained using the p9 configuration.}
    \label{fig:corner_210323A}
\end{figure*}

\begin{figure*}[p]
    \centering
    \includegraphics[width=0.95\textwidth]
    {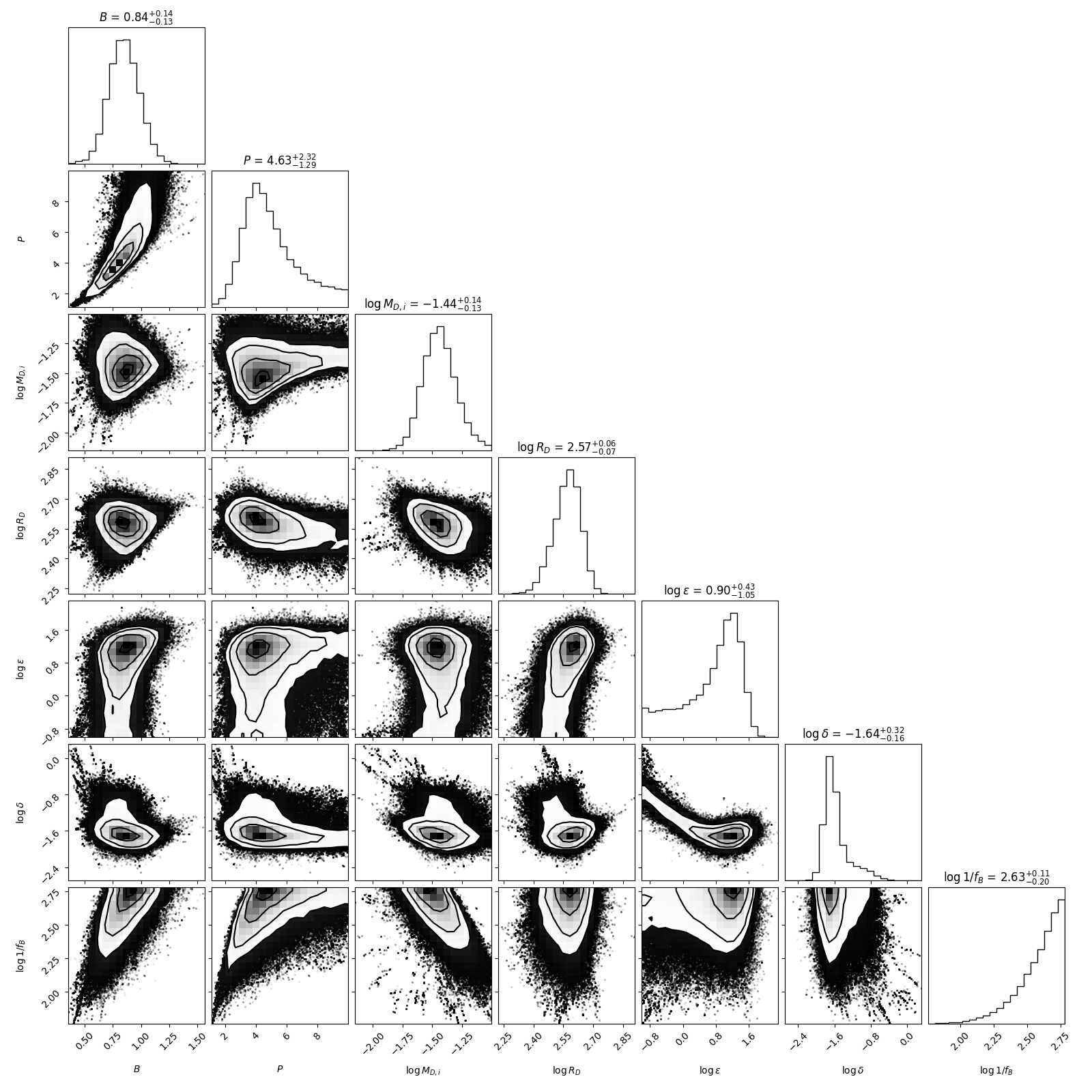}
    \caption{Corner plot showing the posterior
    distributions of the magnetar propeller model parameters
    for GRB~210726A obtained using the p7 configuration.}
    \label{fig:corner_210726A}
\end{figure*}

\begin{figure*}[p]
    \centering
    \includegraphics[width=0.95\textwidth]
    {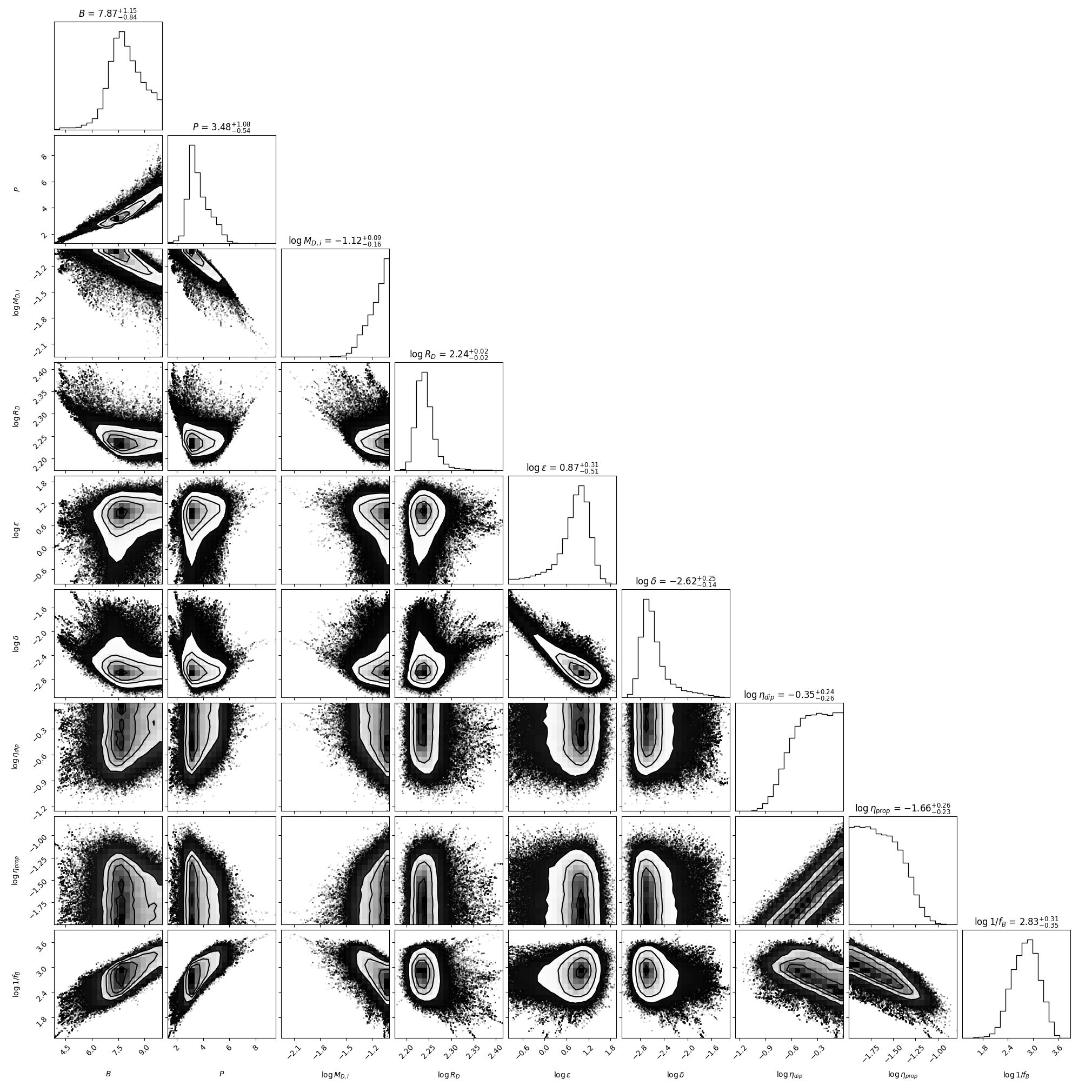}
    \caption{Corner plot showing the posterior
    distributions of the magnetar propeller model parameters
    for GRB~211023B obtained using the p9 configuration.}
    \label{fig:corner_211023B}
\end{figure*}

\begin{figure*}[p]
    \centering
    \includegraphics[width=0.95\textwidth]
    {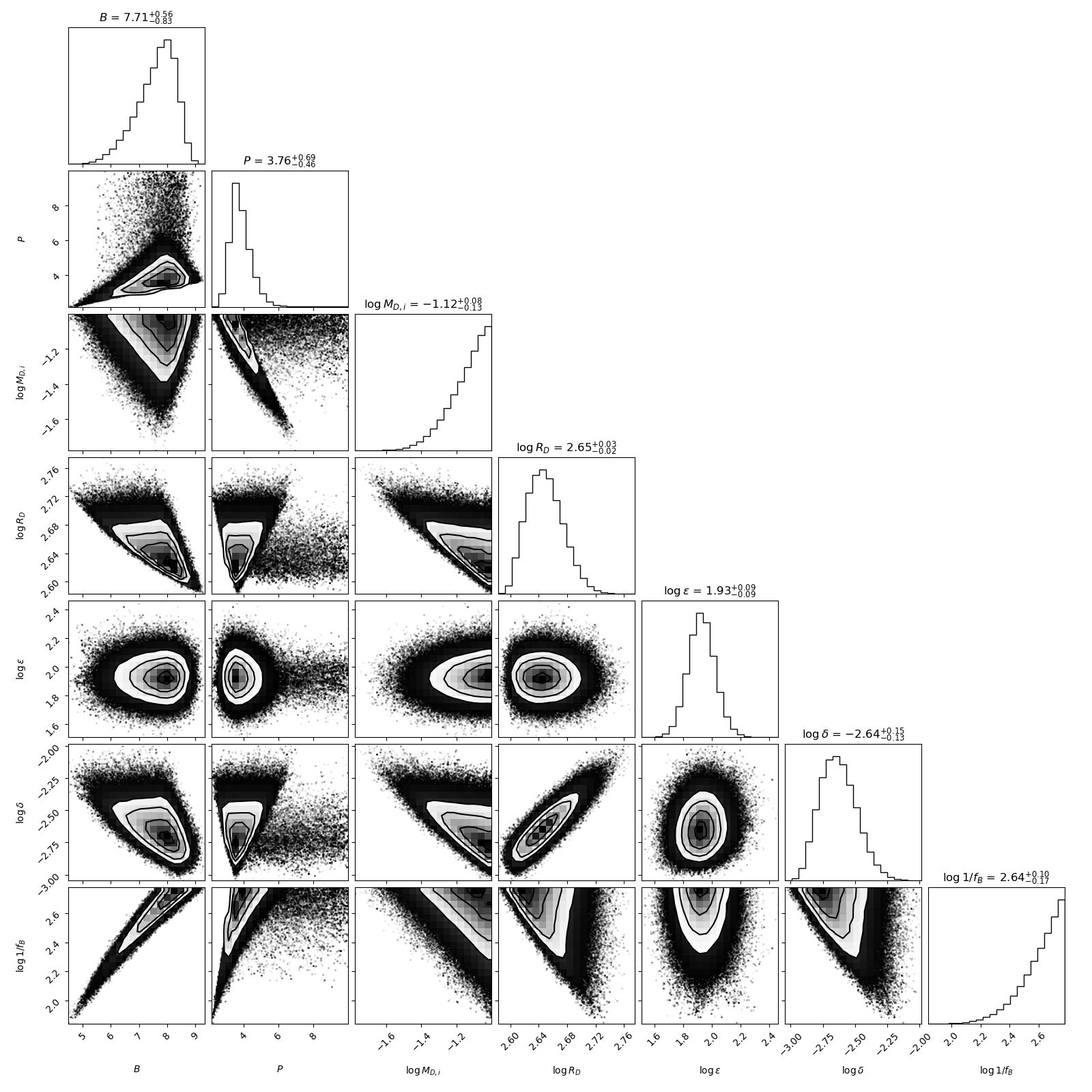}
    \caption{Corner plot showing the posterior
    distributions of the magnetar propeller model parameters
    for GRB~230205A obtained using the p7 configuration.}
    \label{fig:corner_230205A}
\end{figure*}

\begin{figure*}[p]
    \centering
    \includegraphics[width=0.95\textwidth]
    {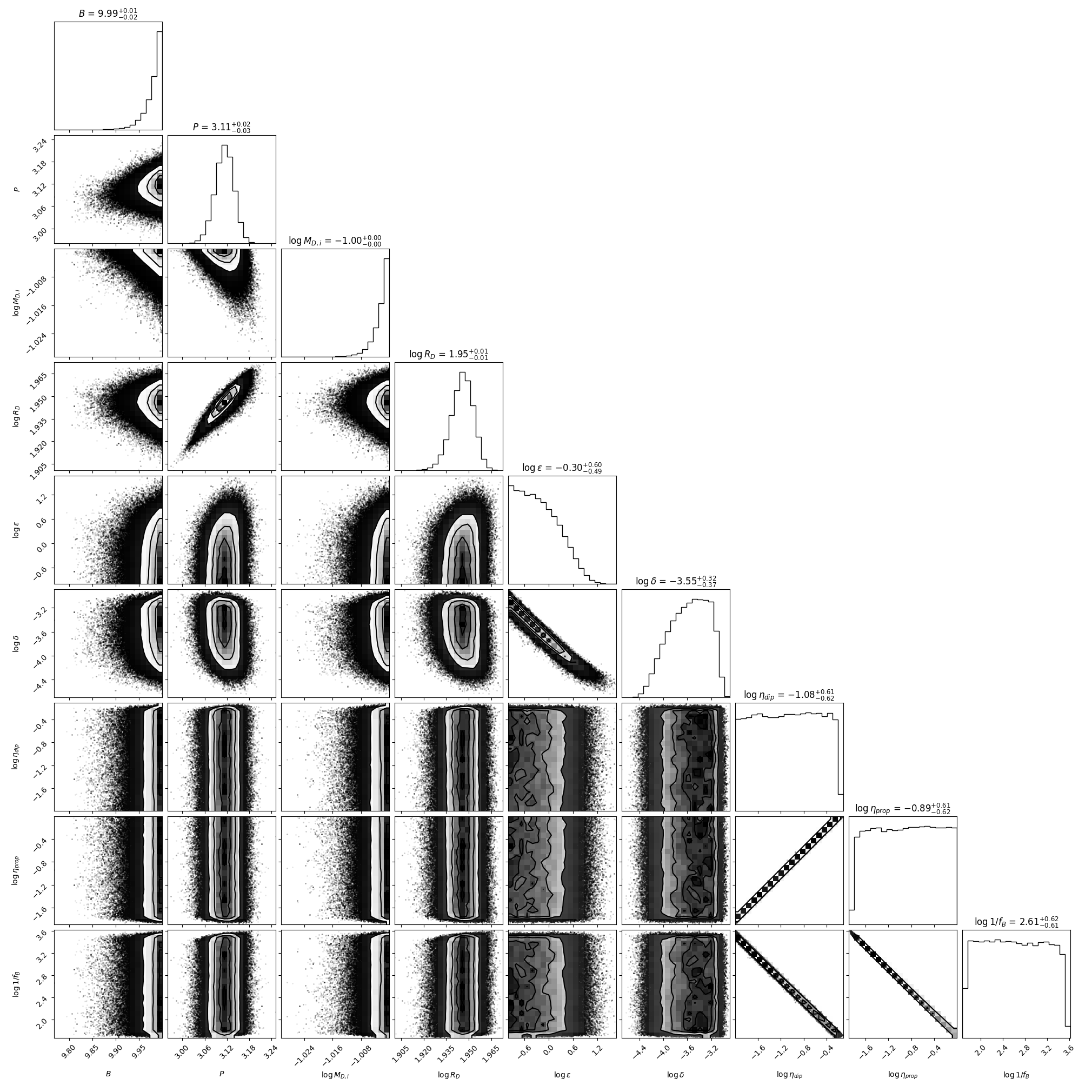}
    \caption{Corner plot showing the posterior
    distributions of the magnetar propeller model parameters
    for GRB~231117A obtained using the p9 configuration.}
    \label{fig:corner_231117A}
\end{figure*}

The corner plots represent the posterior distributions of the magnetar propeller model parameters obtained from the MCMC analysis of the nine sGRBs are presented in
Figs.~\ref{fig:corner_160821B}--\ref{fig:corner_231117A}.


\clearpage


\clearpage


\clearpage


\clearpage


\clearpage


\clearpage


\clearpage


\clearpage


\clearpage


\bsp	
\label{lastpage}
\end{document}